\documentclass[aps,prb,twocolumn,10pt,superscriptaddress,longbibliography,nofootinbib]{revtex4-2}

\usepackage[T1]{fontenc}
\usepackage[english]{babel}
\usepackage{amsmath}        % needed for aligned, etc.
\usepackage{graphicx}
\usepackage{hyperref}
\usepackage{cleveref}
\usepackage[usenames,dvipsnames]{xcolor}
\usepackage[version=3]{mhchem}
\usepackage{booktabs}
\usepackage{orcidlink}
\usepackage{braket}
\usepackage{xspace}

\usepackage[normalem]{ulem} %only for strikeouts in review comments
\definecolor{cream}{RGB}{222,217,201}

\definecolor{petrol}{HTML}{005F6A}

\newcommand{\tc}{$T_\text{c}$}

\newcommand{\ef}{\varepsilon_{\mathrm{F}}}

\newcommand{\fhiaims}{FHI-aims\xspace}
\begin{document}

\title{$T_{\text{c}}$ from real space: first-principles electron–phonon superconductivity in FHI-aims}

\author{Connor L. Box  \orcidlink{0000-0001-7575-7161} \P}
\email{clb228@cam.ac.uk}
\affiliation{Yusuf Hamied Department of Chemistry, University of Cambridge, Cambridge CB2 1EW, United Kingdom}

\author{Pedro N. Ferreira  \orcidlink{0000-0002-1135-0570} \P}
\email{nunesferreira@tugraz.at}
\affiliation{Institute of Theoretical and Computational Physics,
Graz University of Technology, NAWI Graz, 8010 Graz, Austria}

\author{Eva Kogler \orcidlink{0000-0003-3465-8954}}
\affiliation{Institute of Theoretical and Computational Physics,
Graz University of Technology, NAWI Graz, 8010 Graz, Austria}

\author{Reinhard J. Maurer \orcidlink{0000-0002-3004-785X}}
\affiliation{Faculty of Physics, University of Vienna, Kolingasse 14{--}16, 1090 Vienna, Austria}
\affiliation{Institute of Physical Chemistry, Georg-August University, Göttingen 37077, Germany}
\affiliation{Max-Planck-Institute for Multidisciplinary Sciences, Göttingen 37077, Germany}

\author{Christoph Heil \orcidlink{0000-0001-9693-9183}}
\email{christoph.heil@tugraz.at}
\affiliation{Institute of Theoretical and Computational Physics,
Graz University of Technology, NAWI Graz, 8010 Graz, Austria}

\begin{abstract}
First-principles calculations of phonon-mediated superconductivity are well established in plane-wave DFPT and Wannier-interpolation workflows, but remain demanding for large, low-symmetry cells such as those of disordered, defect-rich, or molecular materials. Here, we present the first superconductivity implementation in the all-electron, numeric atom-centered orbital code \fhiaims. Building on its finite-difference electron-phonon (el--ph) coupling framework, the implementation computes phonon linewidths, the isotropic Eliashberg spectral function $\alpha^2F(\omega)$, the coupling constant $\lambda$, and $T_\mathrm{c}$ within the McMillan--Allen--Dynes formalism, and provides input for Migdal--Eliashberg solvers. The implementation is fully internal to \fhiaims, reducing unnecessary I/O and enabling practical calculations for unit cells with more than two hundred atoms. We benchmark the approach on bcc Nb in supercells of up to 216 atoms against \textsc{Quantum ESPRESSO}, whose $\lambda$ and $\omega_{\log}$ we reproduce to within a few percent, and against tunneling data. For the 147-atom cell of Mo$_8$Ga$_{41}$, we obtain a gap ratio $2\Delta_0/k_\mathrm{B}T_\mathrm{c}\simeq4.4$ in agreement with experiment, supporting strong-coupling superconductivity. For the 236-atom cell of the organic superconductor $\kappa$-(BEDT-TTF)$_2$Cu[N(CN)$_2$]Br, we present the first ab initio $\alpha^2F(\omega)$ of a $\kappa$-(BEDT-TTF)$_2X$ salt. The calculated el--ph coupling is weak ($\lambda=0.12$--0.19) and insufficient to account for the experimental $T_\mathrm{c}\approx11.6$\,K, lending further support to an unconventional pairing mechanism.
\end{abstract}

\maketitle

% ----- Optional title/author footnotes preserved as \thanks -----
\begingroup
\renewcommand{\thefootnote}{\P}
\footnotetext[3]{These authors contributed equally to this work.}
\endgroup

%%%MAIN TEXT%%%%
\section{Introduction}

First-principles theory has become a powerful tool for superconductivity research, with remarkable success in predicting new conventional superconductors and their critical temperatures (\tc{}) ahead of experimental synthesis~\cite{pellegrini2024,prasankumar2026}. Such predictions have given rise to entire research fields, most notably those of superhydrides~\cite{pickard2020,semenok2026} and, more recently, high-\tc{} boron--carbon clathrates~\cite{zhu2020,strobel2021,cataldo2022,geng2023}. Beyond materials discovery, first-principles calculations have also helped to resolve long-standing questions about established superconductors, shedding light on the microscopic mechanisms governing their superconducting properties~\cite{heil2017,sanna2023,cucciari2024,ferreira_ab_2024,cucciari2026,ferreira2026}.

To date, however, \emph{ab initio} superconductivity calculations have mostly addressed materials with up to a few tens of atoms in the primitive cell.
The reason is the cost of computing the el--ph coupling. For phonon-mediated superconductors, the central quantity is the Eliashberg spectral function $\alpha^2F(\omega)$, which describes how strongly electrons at the Fermi surface couple to phonons of frequency $\omega$. From it follow the coupling constant $\lambda$ and \tc{}, either from the semi-empirical McMillan--Allen--Dynes formula~\cite{McMillan2968,Dynes1972,allen_transition_1975}, from solving the Migdal--Eliashberg equations~\cite{margine2013,lucrezi2024,mori2024}, or from the gap equation of superconducting density-functional theory~\cite{marques2005,marques2005_2}. The standard way to obtain $\alpha^2F(\omega)$ is density-functional perturbation theory (DFPT)~\cite{DFPT}, which requires the calculation of the self-consistent response to up to $3N$ atomic displacement perturbations for each symmetry-inequivalent phonon wave vector in an $N$-atom cell. The resulting el--ph matrix elements can be further interpolated onto finer electron and phonon grids using Wannier-based techniques, as implemented in the widely used \textsc{EPW} code~\cite{giustino_electron-phonon_2007,noffsinger_epw_2010,ponce2016,lee2023}, to resolve, for instance, the momentum dependence of the el--ph strength and the superconducting gap. This works very well for small, symmetric cells. In large cells of low symmetry, the number of perturbations, the construction of Wannier functions for hundreds of bands, and the storage of the matrix elements all become bottlenecks. Many superconductors of current interest are of exactly this kind: high-entropy alloys~\cite{kozelj_discovery_2014}, low-dimensional systems~\cite{ludbrook_evidence_2015}, surfaces~\cite{zhang_superconductivity_2010}, interfaces~\cite{reyren_superconducting_2007}, defect-rich materials~\cite{ekimov_superconductivity_2004}, complex intermetallics, and molecular crystals all call for cells with hundreds of atoms and little or no symmetry.

Considerable effort has gone into overcoming this size limit. \textsc{EPW} has been scaled to several hundred thousand CPU cores~\cite{lee2023} and to GPU-accelerated machines~\cite{kim_electron-phonon_2026}. In parallel, finite-difference schemes, which extract the el--ph coupling from conventional DFT calculations on supercells with displaced atoms, have been implemented in several atomic-orbital and plane-wave codes and applied to carrier transport, band-gap renormalization, and phonon linewidths~\cite{gunst_epc_2016,ordejon_rubrene_2017,engel_paw_2020,engel_zpr_paw_2022,chaput_finite_2019,chaput_thermoelectric_2026,poliukhin_elephany_2026,guzman_oxide_2026}. These implementations are compared in Table~S1 of the Supplemental Material (SM). A related supercell approach is the special-displacement method of Zacharias and Giustino, which evaluates temperature-dependent electronic and optical properties using representative configurations constructed from phonon modes~\cite{zacharias_one-shot_2016,zacharias_theory_2020}. It provides a complementary route to vibrationally averaged observables, whereas the present work explicitly constructs el--ph matrix elements for superconductivity. 
Existing finite-difference implementations for phonon-mediated superconductivity~\cite{radevych_epw_vasp_2025,nardelli_paoflow_epc_2026} have so far been applied to or validated on prototypical superconductors such as MgB$_2$ and Pb, with few atoms in the primitive cell, and rely on the exchange of large amounts of data between separate programs. What is missing is a tool that takes a superconductor with hundreds of atoms in its unit cell from the crystal structure to \tc{} within a single framework. With this aim, we have developed the superconductivity module in \fhiaims.

\fhiaims~\cite{blum_ab_2009,abbott2026roadmap} is an all-electron, full-potential code based on numeric atom-centered orbitals. Because the basis is localized, it stays compact for open and molecular structures and allows bulk solids, surfaces, and finite clusters to be treated on the same footing. Our new implementation builds on the existing electronic-friction module of the code~\cite{maurer_ab_2016,box_ab_2023} and extends its finite-difference approach to a complete workflow for phonon-mediated superconductivity. The real-space DFPT implementation in \fhiaims~\cite{shang_lattice_2017} is also compatible with the electronic-friction framework~\cite{box_ab_2023}, providing an alternative route to the first-order response needed for el--ph matrix elements. Here we focus on the finite-difference route, which starts from a single set of displaced self-consistent calculations that provides both the phonons and the el--ph matrix elements at the wave vectors commensurate with the simulation cell. From these, $\alpha^2F(\omega)$, $\lambda$, and the Allen--Dynes \tc{} are computed directly in \fhiaims, and the spectral function can be passed on to \textsc{IsoME}~\cite{kogler2025} to solve the isotropic Migdal--Eliashberg equations. To keep cells with hundreds of atoms affordable, we process one displacement at a time, keep only the electronic states near the Fermi level, and use crystal symmetry to reduce the number of displaced calculations. 
In addition, the revised memory layout makes all-atom el--ph calculations practical for cells that exceeded the memory capacity of the previous electronic-friction implementation. 

We first validate the implementation on bcc Nb, a prototypical elemental superconductor, for which plane-wave reference calculations and tunneling spectra are available. In supercells of up to 216 atoms, we reproduce the values of $\lambda$ and of the logarithmic average phonon frequency $\omega_{\log}$ obtained with \textsc{Quantum ESPRESSO} (QE) for the same phonon wave vectors to within about 3\% and 5\%, respectively, and both codes recover the peak positions of the tunneling-derived spectrum~\cite{arnold_proximity_1980}. We then turn to two superconductors whose cell size has so far prevented a first-principles calculation of the el--ph coupling, leaving crucial questions about them open. The first is the intermetallic compound Mo$_8$Ga$_{41}$~\cite{bezinge1984}, treated here in its 147-atom conventional cell, for which experiments have been interpreted in favor of both weak and strong coupling~\cite{verchenko2017,marcin2019,marcin2021,ghimire2024}. We obtain a gap ratio $2\Delta_0/k_\mathrm{B}T_\mathrm{c}\simeq4.4$, in good agreement with the measured values and in support of the strong-coupling picture. The second is the organic superconductor $\kappa$-(BEDT-TTF)$_2$Cu[N(CN)$_2$]Br~\cite{Kini1990}, with 236 atoms in the primitive cell, whose pairing mechanism has been debated for three decades~\cite{Girlando2002,PowellMcKenzie2011}. We present the first parameter-free $\alpha^2F(\omega)$ of a $\kappa$-(BEDT-TTF)$_2X$ salt and find that the coupling is very weak with $\lambda=0.12$--0.19. This is an order of magnitude too small to explain the measured \tc{} of 11.6\,K, so el--ph interaction alone cannot provide the leading pairing instability, consistent with the prevailing view of an unconventional mechanism. In both materials the calculations thus provide a first-principles value of the el--ph coupling strength, which so far was available only from semi-empirical estimates.

The paper is organized as follows. Section~\ref{sec:theory} summarizes the theory that links the el--ph matrix elements in a local-orbital basis to the Eliashberg spectral function, and Sec.~\ref{sec:implementation} describes the implementation and the developments that make large cells tractable. The Nb benchmark is presented in Sec.~\ref{sec:nb_results}, followed by the applications to Mo$_8$Ga$_{41}$ and $\kappa$-(BEDT-TTF)$_2$Cu[N(CN)$_2$]Br. We close with a summary (Sec.~\ref{sec:summary}) and the computational details (Sec.~\ref{sec:methods}).

\section{Theory}\label{sec:theory}
\subsection{Eliashberg theory and McMillan--Allen--Dynes equation}\label{sec:eliashberg}
Eliashberg theory~\cite{migdal1958,eliashberg1960} offers a microscopic, many-body perturbation approach for describing superconducting properties. Within the Nambu--Gor'kov formalism~\cite{Gorkov1957, Nambu}, the superconducting state is described by a $2 \times 2$ matrix Green's function, whose self-energy contains the mass renormalization function $Z_{n\mathbf{k}}$, the shift $\chi_{n\mathbf{k}}$ of the Kohn--Sham eigenenergies, and the anomalous self-energy $\phi_{n\mathbf{k}}$. Neglecting vertex corrections for the el--ph interaction (Migdal's theorem~\cite{migdal1958}) and treating the screened Coulomb interaction in the $GW$ approximation~\cite{Hedin1965, Hybertsen1986} lead to the Eliashberg equations, three coupled equations for $Z_{n\mathbf{k}}$, $\chi_{n\mathbf{k}}$, and $\phi_{n\mathbf{k}}$ on the fermionic Matsubara frequencies, which we summarize in the SM (Sec.~SII). Solved self-consistently, as implemented in \textsc{EPW}~\cite{lee2023,lucrezi2024} and, in isotropic form, in \textsc{IsoME}~\cite{kogler2025}, they yield the superconducting gap function $\Delta(T)=\phi(T)/Z(T)$, and $T_\mathrm{c}$ is the highest temperature at which a nontrivial solution exists. For further approximations, such as the constant-DOS and $\mu^*$ approximations, we refer to Refs.~\cite{lucrezi2024, pellegrini2024, kogler2025}. The el--ph interaction enters these equations only through the Eliashberg spectral function, which is therefore the central quantity a first-principles calculation has to provide.

In the isotropic limit, the coupling is averaged over the Fermi surface for both occupied and unoccupied electronic states, which defines the isotropic Eliashberg spectral function~\cite{Allen1972-deflinewidth,margine2013}
\begin{equation}
\begin{split}
\alpha^2F(\omega) = \frac{1}{N_{\ef}} & \sum_{mn\nu} \int \frac{d\mathbf{k}}{\Omega_\mathrm{BZ}} \int \frac{d\mathbf{q}}{\Omega_\mathrm{BZ}} \, |g_{mn}^{\nu}(\mathbf{k},\mathbf{q})|^2 \\ & \cdot \delta(\varepsilon_{n\mathbf{k}}-\ef) \, \delta(\varepsilon_{m\mathbf{k}+\mathbf{q}}-\ef) \, \delta(\hbar\omega-\hbar\omega_{\mathbf{q}\nu})~,
\end{split}
\label{eq:a2F_iso}
\end{equation}
where $N_{\ef}$ is the electronic density of states (DOS) per spin at the Fermi level and $g_{mn}^{\nu}(\mathbf{k},\mathbf{q})$ are the screened el--ph coupling matrix elements for the scattering of an electron from $n\mathbf{k}$ to $m\mathbf{k}+\mathbf{q}$ by a phonon of branch $\nu$, wave vector $\mathbf{q}$, and frequency $\omega_{\mathbf{q}\nu}$. Spin indices are suppressed in Eq.~\eqref{eq:a2F_iso}; in the linewidth expressions of Sec.~\ref{sec:linewidths}, the sum over the spin channels $\sigma$ is written explicitly.

The Eliashberg spectral function $\alpha^2F(\omega)$ can also be defined via the el--ph linewidth $\gamma_{\mathbf{q}\nu}$:
\begin{equation}
\alpha^2F(\omega) = \frac{1}{4\pi N_{\ef}} \frac{1}{N_q} \sum_{\mathbf{q}\nu} \frac{\gamma_{\mathbf{q}\nu}}{\hbar\omega_{\mathbf{q}\nu}} \, \delta\!\left(\hbar\omega-\hbar\omega_{\mathbf{q}\nu}\right),
\label{eq:a2F_gamma}
\end{equation}
where $N_q$ is the number of phonon wave vectors. Here, $\gamma_{\mathbf{q}\nu}$ is taken as the full width at half maximum (FWHM), summed over both spin channels; Allen's original work~\cite{Allen1972-deflinewidth} used the half width at half maximum (HWHM), for which the prefactor is $1/(2\pi N_{\ef})$.

In case one does not want to solve the set of Eliashberg equations, the Allen–Dynes modification of the McMillan equation~\cite{McMillan2968, Dynes1972, allen_transition_1975} is an empirical and commonly applied approximation that yields a closed-form expression for $T_\text{c}$:
\begin{equation}\label{eq:allen_dynes}
T_{\mathrm{c}} = f_1 f_2 \frac{\hbar \omega_{\log}}{1.20 k_\mathrm{B}}
\exp\!\left[-\frac{1.04(1+\lambda)}{\lambda - \mu^*(1+0.62\lambda)}\right].
\end{equation}
This equation links microscopic el--ph physics to the macroscopic $T_\text{c}$ via three central ingredients:  
(i) the el--ph coupling constant $\lambda$, (ii) the characteristic phonon frequency scale $\omega_{\log}$, and (iii) the Coulomb pseudopotential $\mu^*$.  

The total coupling constant $\lambda$, which quantifies the electron mass renormalization due to phonon dressing, is related to the Eliashberg spectral function via
\begin{equation}\label{eq:lambda_modes}
\lambda = 2 \int d\omega \, \frac{\alpha^2F(\omega)}{\omega} = \frac{1}{N_q} \sum_{\mathbf{q}\nu} \frac{\gamma_{\mathbf{q}\nu}}{2\pi N_{\ef} (\hbar\omega_{\mathbf{q}\nu})^{2}},
\end{equation}
and thus can be evaluated directly from the mode linewidths. Each term of the sum is the mode-resolved coupling strength, $\lambda_{\mathbf{q}\nu}=\gamma_{\mathbf{q}\nu}/[2\pi N_{\ef}(\hbar\omega_{\mathbf{q}\nu})^{2}]$, so that $\lambda=N_q^{-1}\sum_{\mathbf{q}\nu}\lambda_{\mathbf{q}\nu}$.

The prefactors $f_1$ and $f_2$ extend the formula beyond the weak-coupling regime: $f_1$ corrects for strong coupling (large $\lambda$), while $f_2$ incorporates details of the phonon spectral shape:
\begin{equation}
\begin{aligned}
f_1 &= \left( 1 + \left[\frac{\lambda}{2.46(1+3.8\mu^*)}\right]^{3/2} \right)^{1/3}, \\
f_2 &= \left( 1 + \frac{\lambda^2\left(\bar{\omega}_2/\omega_{\log}-1\right)}
{\lambda^2 + \left[1.82\left(1+6.3\mu^*\right)\left(\bar{\omega}_2/\omega_{\log}\right)\right]^2} \right).
\end{aligned}
\end{equation}
Both $\omega_{\log}$ and $\bar{\omega}_2$ are moments of $\alpha^2F(\omega)$ and, like $\lambda$, follow directly from the mode linewidths:
\begin{equation}\label{eq:spectral_moments}
\begin{aligned}
\omega_{\log} &= \exp\!\left[ \frac{2}{\lambda} \int d\omega \, \frac{\alpha^2F(\omega)}{\omega} \ln \omega \right] \\
&= \exp\!\left[ \frac{1}{N_q\lambda} \sum_{\mathbf{q}\nu} \lambda_{\mathbf{q}\nu} \ln \omega_{\mathbf{q}\nu} \right], \\[4pt]
\bar{\omega}_2 &= \left[ \frac{2}{\lambda} \int d\omega \, \alpha^2F(\omega)\, \omega \right]^{1/2}
= \left[ \frac{1}{N_q\lambda} \sum_{\mathbf{q}\nu} \lambda_{\mathbf{q}\nu}\, \omega_{\mathbf{q}\nu}^{2} \right]^{1/2},
\end{aligned}
\end{equation}
that is, the $\lambda_{\mathbf{q}\nu}$-weighted geometric mean and root mean square of the phonon frequencies. We keep $\hbar$ explicit throughout: $\gamma_{\mathbf{q}\nu}$, $\hbar\omega$, and the electronic energies are energies, and $N_{\ef}$ is a number of states per energy, so that $\alpha^2F(\omega)$, $\lambda_{\mathbf{q}\nu}$, and $\lambda$ are dimensionless. Because the weights $\lambda_{\mathbf{q}\nu}/(N_q\lambda)$ sum to one, the logarithm in Eq.~\eqref{eq:spectral_moments} can be taken in any unit of $\omega$, and $\omega_{\log}$ carries that unit. We quote $\omega_{\log}$ and $\bar{\omega}_2$ as energies $\hbar\omega$.

For Nb and $\kappa$-(BEDT-TTF)$_2$Cu[N(CN)$_2$]Br, we report in the following $\lambda$, $\omega_{\log}$, and the Allen--Dynes $T_\mathrm{c}$ [Eq.~\eqref{eq:allen_dynes}], evaluated within \fhiaims. For Mo$_8$Ga$_{41}$, whose coupling strength is debated, we solve the isotropic Migdal--Eliashberg equations with \textsc{IsoME}~\cite{kogler2025}, as this yields, in addition to \tc, the gap $\Delta(T)$ and thus the gap ratio $2\Delta_0/k_\mathrm{B}T_\mathrm{c}$, and also treats strong coupling without the empirical fit underlying Eq.~\eqref{eq:allen_dynes}.

\subsection{Phonon linewidths}\label{sec:linewidths}

The phonon linewidth $\gamma_{\mathbf{q}\nu}$ is evaluated directly from mode-resolved el--ph couplings. We obtain the matrix element introduced in Eq.~\eqref{eq:a2F_iso} by projecting the Cartesian derivative couplings onto a normalized eigenvector of the mass-weighted dynamical matrix:
\begin{equation}
g_{\sigma mn}^{\nu}(\mathbf{k},\mathbf{q})
=\left(\frac{\hbar}{2\omega_{\mathbf{q}\nu}}\right)^{1/2}
\sum_{a\kappa}\frac{e^{a\kappa}_{\mathbf{q}\nu}}{\sqrt{M_a}}
\tilde{g}^{a\kappa}_{\sigma mn}(\mathbf{k},\mathbf{q}).
\label{eq:mode_epc}
\end{equation}
Here $a$ and $\kappa$ label atoms and Cartesian directions, $M_a$ is the atomic mass, $\sigma$ is the spin index, and $\sum_{a\kappa}|e^{a\kappa}_{\mathbf{q}\nu}|^2=1$. The Cartesian elements $\tilde{g}^{a\kappa}_{\sigma mn}$ have units of energy per length and are constructed from Hamiltonian and overlap derivatives as described in Sec.~\ref{sec:epc_local} and Refs.~\cite{maurer_ab_2016,box_ab_2023}.

For finite phonon energy and electronic temperature, the single-delta (SD) linewidth is evaluated as~\cite{Allen1972-deflinewidth,calandra_electron-phonon_2005,maurer_ab_2016,box_ab_2023}
\begin{equation}
\begin{split}
\gamma_{\mathbf{q}\nu}^{\mathrm{SD}}
&=2\pi\hbar\omega_{\mathbf{q}\nu}
\sum_{\sigma mn}\int\frac{d\mathbf{k}}{\Omega_\mathrm{BZ}}
\left|g_{\sigma mn}^{\nu}(\mathbf{k},\mathbf{q})\right|^2 \\
&\quad\cdot\frac{f_{\sigma n\mathbf{k}}-f_{\sigma m\mathbf{k}+\mathbf{q}}}
{\Delta\varepsilon_{\sigma mn}(\mathbf{k},\mathbf{q})}
\delta\!\left(\Delta\varepsilon_{\sigma mn}(\mathbf{k},\mathbf{q})
-\hbar\omega_{\mathbf{q}\nu}\right),
\end{split}
\label{eq:linewidth_sd}
\end{equation}
where $\Delta\varepsilon_{\sigma mn}(\mathbf{k},\mathbf{q})=\varepsilon_{\sigma m\mathbf{k}+\mathbf{q}}-\varepsilon_{\sigma n\mathbf{k}}$ and $f$ denotes the Fermi--Dirac occupation. The linewidth convention is the FWHM. 

When the phonon energy and electronic temperature are small compared with the electronic energy scales, the electronic weight reduces to a double-delta (DD) Fermi-surface average. This gives Allen's expression~\cite{Allen1972-deflinewidth}, also used in QE~\cite{giannozzi_quantum_2009}:
\begin{equation}
\begin{split}
\gamma_{\mathbf{q}\nu}^{\mathrm{DD}}
&=2\pi\hbar\omega_{\mathbf{q}\nu}
\sum_{\sigma mn}\int\frac{d\mathbf{k}}{\Omega_\mathrm{BZ}}
\left|g_{\sigma mn}^{\nu}(\mathbf{k},\mathbf{q})\right|^2 \\
&\quad\cdot\delta\!\left(\varepsilon_{\sigma n\mathbf{k}}-\ef\right)
\delta\!\left(\varepsilon_{\sigma m\mathbf{k}+\mathbf{q}}-\ef\right).
\end{split}
\label{eq:allen}
\end{equation}
In both expressions and in $N_{\ef}$, the electronic delta functions are replaced by normalized Gaussians of standard deviation $\sigma_{\mathrm{el}}$ (SM). All phonons and linewidths in this work are evaluated at the $\Gamma$ point of the simulation cell ($\mathbf{q}=0$), so that the sums in Eqs.~\eqref{eq:a2F_gamma} and~\eqref{eq:lambda_modes} run over its $\Gamma$-point modes with $N_q=1$ and $N_{\ef}$ taken per simulation cell. For a supercell, these modes comprise the commensurate wave vectors of the primitive cell (see SM).

In Migdal--Eliashberg theory (Sec.~\ref{sec:eliashberg}), pairing arises from electrons that scatter between states on the Fermi surface by exchanging virtual phonons, which need not conserve energy. Equation~\eqref{eq:a2F_iso} defines the phonon-frequency
distribution of the el--ph coupling averaged
over the Fermi surface (see the derivation from the
electron self-energy in the SM), and the double-delta linewidth expression,
Eq.~\eqref{eq:allen}, contains the same Fermi-surface
average for each phonon mode. The single-delta phonon linewidth of Eq.~\eqref{eq:linewidth_sd} explicitly describes a real process, the decay of a phonon into an electron--hole pair, which conserves energy and depends on the thermal occupations of the electronic states. Allen's relation states that this decay rate reduces to the Fermi-surface average of Eq.~\eqref{eq:a2F_iso} to leading order in $\hbar\omega_{\mathbf{q}\nu}$ and $k_\mathrm{B}T$ relative to the electronic energies involved, which is what allows $\alpha^2F(\omega)$ to be expressed through a linewidth. Where the two quantities differ, the Fermi-surface average remains the relevant one for pairing. The clearest example is the limit $\mathbf{q}\to 0$ for optical phonons: intraband electron--hole pairs with wave vector $\mathbf{q}$ have energies of at most about $\hbar v_\mathrm{F}|\mathbf{q}|$, with $v_\mathrm{F}$ the Fermi velocity, so for $|\mathbf{q}|\lesssim\omega_{\mathbf{q}\nu}/v_\mathrm{F}$ energy conservation closes the intraband decay channel and the intraband linewidth vanishes~\cite{calandra_electron-phonon_2005}. The coupling itself is not affected by this kinematic restriction: at $\mathbf{q}=0$, the intraband matrix element is proportional to the first-order shift of $\varepsilon_{\sigma n\mathbf{k}}-\ef$ under the phonon displacement, i.e., a deformation potential (Sec.~\ref{sec:epc_local}). Long-wavelength phonons therefore continue to couple states on the Fermi surface and contribute to pairing and to the mass enhancement, with a phase space proportional to $1/|\mathbf{q}|$ that is integrable. The effects of finite phonon energy and temperature on superconductivity are accounted for in the Eliashberg equations themselves, through the Matsubara frequencies and, when the electronic structure varies on the scale of the phonon energies, through their full-bandwidth form~\cite{lucrezi2024,kogler2025}.
We therefore use the double-delta expression throughout. For Nb, the SM compares both expressions; for the largest cell, they agree to within 1\% in $\lambda$.

\subsection{Electron--phonon coupling matrix elements in a local orbital basis}
\label{sec:epc_local}

The Cartesian matrix elements $\tilde{g}^{a\kappa}_{\sigma mn}$ follow from the first-order Hamiltonian and overlap derivatives with respect to atomic displacements, $H^{a\kappa,(1)}_{ij}$ and $S^{a\kappa,(1)}_{ij}$, in the basis of numeric atom-centered orbitals, projected onto the Kohn--Sham states~\cite{maurer_ab_2016, box_ab_2023}. These derivatives can be evaluated either via DFPT or finite-difference displacements; here we use the latter. The working expressions are given in the SM.

The full matrix elements $\tilde{g}$ contain the overlap derivatives weighted by the Kohn--Sham energies of the two states involved (see SM). The Head-Gordon--Tully (HGT) approximation replaces the
Kohn--Sham energies multiplying the overlap derivatives
by the Fermi energy $\ef$~\cite{HGT1992,maurer_ab_2016,box_ab_2023},
\begin{equation}\label{eq:HGT}
    G^{a\kappa,\mathrm{HGT}}_{ij}(\mathbf{k},\mathbf{q}) =
    H^{a\kappa,(1)}_{ij}(\mathbf{k},\mathbf{q})
    - \ef S^{a\kappa,(1)}_{ij}(\mathbf{k},\mathbf{q}),
\end{equation}
whose projection onto the Kohn--Sham states we denote by $\tilde{g}^{\mathrm{HGT}}$ (indices suppressed). 
We use these matrix elements with both linewidth expressions.
For the double-delta expression, the replacement becomes
exact as the electronic broadening tends to zero, since
both electronic states are restricted to the Fermi surface.
This is used for efficiency reasons; replacing the state-dependent eigenvalue factors by $\ef$ allows the Hamiltonian and overlap derivatives to be combined before projection onto the Kohn--Sham states. The resulting $\tilde{g}^{\mathrm{HGT}}$ elements can be evaluated using two matrix multiplications, avoiding the separate eigenvalue-weighted one-sided overlap terms. For Nb, $\tilde{g}^{\mathrm{HGT}}$ and $\tilde{g}$ give double-delta values that agree within 2.3\% in $\lambda$ and 4.6\% in $T_\mathrm{c}$ over the full broadening range (SM), consistent with the few-percent changes in relaxation rates found for aperiodic systems~\cite{maurer_ab_2016}. All results in this work use $\tilde{g}^{\mathrm{HGT}}$ for the interband elements.

At $\mathbf{q}=0$, the intraband element $\langle\psi_{\sigma n\mathbf{k}}|H^{a\kappa,(1)}-\varepsilon_{\sigma n\mathbf{k}}S^{a\kappa,(1)}|\psi_{\sigma n\mathbf{k}}\rangle$ is, for a nondegenerate state, the first-order change of the band energy $\varepsilon_{\sigma n\mathbf{k}}$ under the displacement $R_{a\kappa}$ (Hellmann--Feynman theorem). For metallic systems, the Fermi level itself shifts under the perturbation, which adds the correction $-\partial\ef/\partial R_{a\kappa}$ (see SM), so that these intraband elements are deformation potentials, $\partial(\varepsilon_{\sigma n\mathbf{k}}-\ef)/\partial R_{a\kappa}$. These intraband elements enter the double-delta linewidth expression (Eq.~\eqref{eq:allen}) at $\mathbf{q}=0$; they do not contribute to Eq.~\eqref{eq:linewidth_sd}, where $f_{\sigma n\mathbf{k}}=f_{\sigma m\mathbf{k}}$ for $m=n$.
In the discrete Brillouin-zone average, the primitive-cell $\mathbf{q}=0$ point carries weight $1/N_q$, where $N_q$ is the number of primitive-cell wave vectors represented by the supercell. At fixed electronic broadening, increasing the supercell size therefore reduces the integration weight of these $\mathbf{q}=0$ intraband terms.

\section{Implementation}
\label{sec:implementation}
The implementation extends the finite-difference electronic-friction machinery of \fhiaims~\cite{maurer_ab_2016,box_ab_2023} into an integrated workflow for phonon-mediated superconductivity. A single set of displaced self-consistent calculations supplies both ingredients of the theory: the force response, from which the Hessian and thus the phonon frequencies and eigenvectors follow, and the Hamiltonian and overlap derivatives, from which the el--ph matrix elements of Sec.~\ref{sec:epc_local} are constructed. The mode linewidths, the Eliashberg spectral function, its moments, and the Allen--Dynes \tc{} are then evaluated within \fhiaims itself, so that no Hamiltonian, overlap, or wave-function data have to be passed to an external program. For cells with hundreds of atoms, such a calculation is limited by three factors: the memory required to hold the electronic response, the cost of evaluating the linewidths of a large number of modes, and the number of displaced calculations. The developments described in the following address these three factors in turn.

The memory demand is controlled by treating one displacement at a time. The earlier implementation kept the Hamiltonian and overlap derivatives for every Cartesian coordinate until all couplings had been formed. In the revised workflow, each displacement is passed through the transformation to the Kohn--Sham representation as soon as its derivatives are available, the large work arrays that hold the derivatives are reused for the next displacement, and only the resulting couplings $\tilde{g}$ are stored. Additionally, since the linewidth expressions of Sec.~\ref{sec:linewidths} draw only on states close to the Fermi level, the couplings are retained for a selected window of electronic states around $\ef$, and the transformation itself is restricted to the same window, which avoids the construction of matrix elements that would subsequently be discarded. The displaced calculations themselves inherit the local sparse matrix storage, load-balanced real-space integration, and distributed matrix operations present in \fhiaims for large system sizes.

The linewidths are obtained from the retained couplings by projecting them onto the phonon eigenvectors, in blocks of modes, before the sum over electronic transitions is carried out (Sec.~\ref{sec:linewidths}). This avoids forming the full electronic friction tensor as in Refs.~\cite{maurer_ab_2016,box_ab_2023}.  Because the couplings remain available, scans over the electronic broadening $\sigma_{\mathrm{el}}$ and over the electronic temperature reuse them and require no further self-consistent calculations.

The remaining cost lies in the displaced self-consistent calculations, of which central finite differences for $N$ atoms require up to $6N$. Space-group symmetry, which we determine with spglib~\cite{togo2024}, reduces this number. Only symmetry-inequivalent representative atoms are displaced, and only along the directions required by their site symmetry; the Hamiltonian and overlap derivatives, the rows of the force-constant matrix, and the chemical-potential responses for all other atoms and directions are reconstructed by applying the symmetry operations. A separate negative displacement is omitted wherever a site-symmetry operation maps it onto the positive one, e.g., for niobium, a single displaced self-consistent field (SCF) calculation suffices. Regression tests for Nb and MgB$_2$ are hosted with the code. In these tests, the symmetry treatment agrees with the non-symmetry treatment; the Hessians agree within 0.1\% in relative Frobenius norm, and the double-delta $\lambda$ and Allen--Dynes \tc{} agree within 0.1\%.
The real-space matrices needed for the reconstruction are shared among the MPI tasks of each compute node, which keeps the scheme compatible with local sparse storage and load balancing. For the two large cells considered below, symmetry reduces the number of displaced calculations from 882 to 147 (Mo$_8$Ga$_{41}$) and from 1416 to 191 ($\kappa$-Br); see Secs.~\ref{sec:mo8ga41_methods} and~\ref{sec:kappabr_methods}. The code supports writing the completed responses of the representative atoms to checkpoints, so that an interrupted calculation resumes with the remaining displacements.

The output comprises the total and atom-resolved phonon densities of states and Eliashberg spectral functions, the moments of Eqs.~\eqref{eq:lambda_modes} and \eqref{eq:spectral_moments} evaluated directly from the discrete modes, and the Allen--Dynes \tc. The broadened Eliashberg spectral function can be read directly by \textsc{IsoME}~\cite{kogler2025}, which provides the link to isotropic Migdal--Eliashberg calculations.

\section{Results}
\subsection{Convergence and numerical stability for niobium}
\label{sec:nb_results}
We benchmark the implementation on bcc Nb, a well-studied conventional superconductor with experimental el--ph spectra and established plane-wave treatments. Although its small primitive cell is naturally suited to reciprocal-space approaches, Nb provides a demanding reference for assessing the accuracy and convergence of the present supercell implementation. We examine convergence with electronic sampling and supercell size and compare with QE~\cite{giannozzi_quantum_2009,giannozzi_advanced_2017} and tunneling-derived spectral data~\cite{arnold_proximity_1980}. As we show below, \fhiaims reproduces the QE results closely, and both codes overestimate the experimental \tc{} by a similar margin, as expected for a description of Nb that includes only the el--ph interaction. Computational parameters and broadening conventions are collected in Sec.~\ref{sec:nb_methods}.

\begin{figure*}
    \centering
    \includegraphics[width=\linewidth]{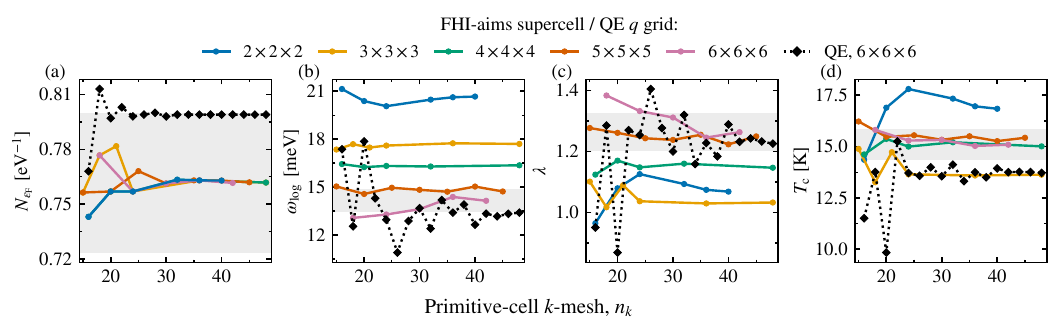}
    \caption{Electronic-sampling and supercell dependence of bcc Nb properties. Colors identify the supercell repetitions of the one-atom primitive cell. The horizontal axis is the primitive-equivalent electronic mesh dimension $n_k$. Panels show (a) the DOS at the Fermi level per atom and per spin, (b) $\omega_{\log}$, (c) $\lambda$, and (d) Allen--Dynes \tc. Gray bands span $\pm5\%$ of each property for the largest-cell \fhiaims reference at $n_k=42$; black diamonds joined by dotted lines show QE results. Both codes use $\mu^*=0.13$ and the double-delta expression; the \fhiaims results use $\sigma_{\mathrm{el}}=0.20$~eV and QE uses $\sigma_{\mathrm{el}}\approx0.212$~eV.
    }
    \label{fig:smear-kmesh-convergence}
\end{figure*}

Figure~\ref{fig:smear-kmesh-convergence} shows the dependence of the double-delta results on electronic sampling and supercell size, using the near-matched electronic broadenings specified in Sec.~\ref{sec:nb_methods}. The DOS per atom and per spin approaches approximately 0.76~states/eV for the denser electronic meshes, with little dependence on supercell size. The phonon-weighted quantities retain a more pronounced cell dependence. In particular, $\omega_{\log}$ decreases from approximately 20.7~meV in the $2\times2\times2$ cell to 14.1~meV in the $6\times6\times6$ cell, while $\lambda$ increases from approximately 1.07 to 1.26 at the dense meshes shown. The denser electronic meshes reduce the sampling variation within each cell, while the changes with cell size reflect the increasing resolution of the folded phonon grid.

At the chosen electronic broadening, $\sigma_{\mathrm{el}}=0.20$~eV, the largest cell with $n_k=42$ serves as our reference and gives $\lambda=1.264$, $\omega_{\log}=14.14$~meV, and $T_{\mathrm{c}}=15.09$~K for $\mu^*=0.13$. Increasing its electronic mesh from $6\times6\times6$ to $7\times7\times7$ changes $\lambda$ from 1.246 to 1.264, $\omega_{\log}$ from 14.39 to 14.14~meV, and \tc{} from 15.03 to 15.09~K. The dense $5\times5\times5$ results lie slightly higher, at $T_{\mathrm{c}}\approx15.3\text{--}15.5$~K. The residual changes in $\lambda$ and $\omega_{\log}$ partly compensate in \tc; thus, stability of the transition-temperature estimate does not establish stability of the underlying spectral moments. The remaining broadening dependence is examined in Fig.~S2, and the following QE comparison uses near-matched electronic broadenings. 

These reference values agree closely with QE for the same $6\times6\times6$ phonon $\mathbf{q}$ grid. At $n_k=48$, QE gives $\lambda=1.226$, $\omega_{\log}=13.40$~meV, and $T_{\mathrm{c}}=13.72$~K, so that $\lambda$ and $\omega_{\log}$ differ by only 3\% and 5\%, respectively. The QE values are themselves well converged with respect to electronic sampling: over $n_k=42$--48, they vary by less than 2\% in $\lambda$ and $\omega_{\log}$, while $T_{\mathrm{c}}$ spans 13.72--13.77~K (less than 0.4\%). The DOS at the Fermi level, which approaches approximately 0.80~states/eV in QE, agrees with \fhiaims to within about 5\%. The two calculations differ slightly in electronic and phonon broadening and in the Fermi-level convention (Sec.~\ref{sec:nb_methods}), as well as in their all-electron and plane-wave descriptions of the electronic structure; given these differences, agreement to within a few percent in the coupling strength and phonon energy scale is very good. Both data sets are also in line with earlier DFPT calculations, which obtained $\lambda=1.23$ and $\omega_{\log}=157$~K (13.5~meV) for Nb~\cite{tsutsumi_effect_2020}.

The single-delta results at 0~K in Fig.~S1 of the SM show broadly similar electronic-mesh trends to the double-delta results, apart from isolated numerical instabilities, most notably for the $2\times2\times2$ cell at its highest electronic mesh. These numerical instabilities displayed by SD are reduced substantially when the electronic temperature in the occupation factors is raised from 0 to 25~K (Fig.~S5 of the SM).

The broadening series in Fig.~S2 of the SM shows the remaining electronic-integration dependence. For the $6\times6\times6$ cell with $n_k=42$, reducing $\sigma_{\mathrm{el}}$ from 0.20 to 0.10~eV increases $\lambda$ from 1.264 to 1.288 and \tc{} from 15.09 to 15.59~K, while $\omega_{\log}$ changes from 14.14 to 14.24~meV. At 0.05~eV, increasing the electronic mesh from $6\times6\times6$ to $7\times7\times7$ changes \tc{} from 15.52 to 16.52~K. Smaller broadenings therefore call for denser electronic sampling.

\begin{figure}
    \centering
    \includegraphics[width=\linewidth]{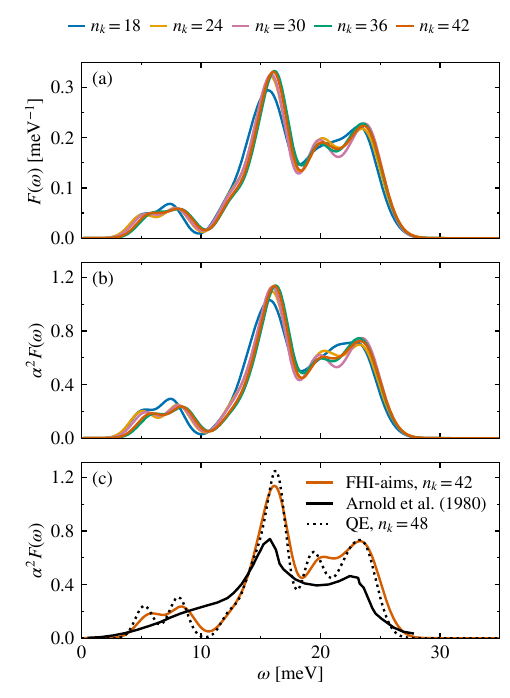}
    \caption{Spectral properties of the $6\times6\times6$ Nb supercell. (a) Phonon DOS normalized per atom and (b) double-delta Eliashberg spectral function for primitive-equivalent electronic mesh dimensions $n_k=18$, 24, 30, 36, and 42. (c) The $n_k=42$ Eliashberg function is compared to the experimental Eliashberg spectral function extracted from tunneling measurements by Arnold \emph{et al.}~\cite{arnold_proximity_1980} (digitized from the same reference) and the QE reference at $n_k=48$ (dotted black curve). The electronic Gaussian standard deviations are $\sigma_{\mathrm{el}}=0.20$~eV for \fhiaims and $\sigma_{\mathrm{el}}\approx0.212$~eV for QE.
    Further details are specified in Sec.~\ref{sec:nb_methods}.
    }
    \label{fig:a2F-kmesh-convergence}
\end{figure}

Figure~\ref{fig:a2F-kmesh-convergence} shows similar phonon DOS and Eliashberg spectra for the denser electronic meshes of the $6\times6\times6$ cell, with a dominant feature near 16~meV and higher-energy structure around 20--24~meV. The single-delta spectra at 0~K closely resemble the double-delta spectra for this cell (Fig.~S4 of the SM). The QE spectrum in Fig.~\ref{fig:a2F-kmesh-convergence}(c) shows the same peak positions, with a principal peak approximately 10\% higher than in \fhiaims, similar higher-energy intensity, and more pronounced low-energy structure. Its narrower phonon Gaussian can sharpen the peaks and contributes to these differences in shape.

Both calculations reproduce the energy range and principal peak positions of the tunneling-derived spectrum~\cite{arnold_proximity_1980} but overestimate its intensity, and both Allen--Dynes estimates exceed the experimental transition temperature of approximately 9.3~K, by 5.8~K in \fhiaims and 4.4~K in QE. Such an overestimate is expected when only the el--ph interaction is taken into account. In Nb, spin fluctuations (paramagnons) counteract phonon-mediated $s$-wave pairing and contribute about 0.2 to the mass enhancement, which substantially reduces \tc{}~\cite{rietschel_role_1979}. Neither contribution is contained in $\alpha^2F(\omega)$ or in the conventional Coulomb pseudopotential $\mu^*=0.13$. First-principles calculations within superconducting density-functional theory find that spin fluctuations lower the \tc{} of Nb by 3--4~K~\cite{tsutsumi_effect_2020}, comparable to the overestimation found here. Within the Allen--Dynes expression, reproducing the experimental \tc{} with the present \fhiaims mode moments would require $\mu^*\approx0.23$, compared with $\mu^*\approx0.21$ using the QE spectral moments. These estimates are comparable to the enhanced values of 0.22--0.24 adopted in previous Eliashberg and Allen--Dynes studies of Nb~\cite{zarea_effects_2023,ferreira_ab_2024}. The tunneling spectrum is obtained by inverting junction characteristics with phonon-only Eliashberg equations, in which paramagnons with frequencies well above the phonon range are indistinguishable from a reduced $\alpha^2F(\omega)$ and an enhanced $\mu^*$~\cite{daams_simulation_1981}, so its smaller weight compared with both calculations is consistent with this picture. The deviation from experiment is therefore a property of the el--ph level of theory common to both codes, rather than a consequence of incomplete convergence or of the implementation.

Taken together, the Nb benchmark shows that \fhiaims closely reproduces the phonon energy scales and coupling strength obtained with QE for the same phonon wave vectors, with residual differences of a few percent. The double-delta results exhibit stable electronic-mesh trends at the chosen broadening, while the supercell and broadening series provide a systematic route to assessing convergence. The overestimate of \tc{} relative to experiment is shared by both codes and reflects the spin fluctuations that lie outside el--ph theory. This agreement and predictable numerical behavior support the implementation and provide confidence in applying it to structurally complex intermetallic and molecular cells that are less commonly treated in plane-wave el--ph studies.

\subsection{Showcase systems}

We now apply the implementation to two superconductors beyond the size of typical first-principles el--ph calculations. The intermetallic Mo$_8$Ga$_{41}$ (147 atoms) addresses an open question about the coupling strength, and the molecular crystal $\kappa$-(BEDT-TTF)$_2$Cu[N(CN)$_2$]Br (236 atoms) demonstrates the approach for a material composed of light elements and with a low-symmetry cell.

\subsubsection{Mo$_8$Ga$_{41}$}

\begin{figure*}[t]
    \centering
    \includegraphics[width=\linewidth]{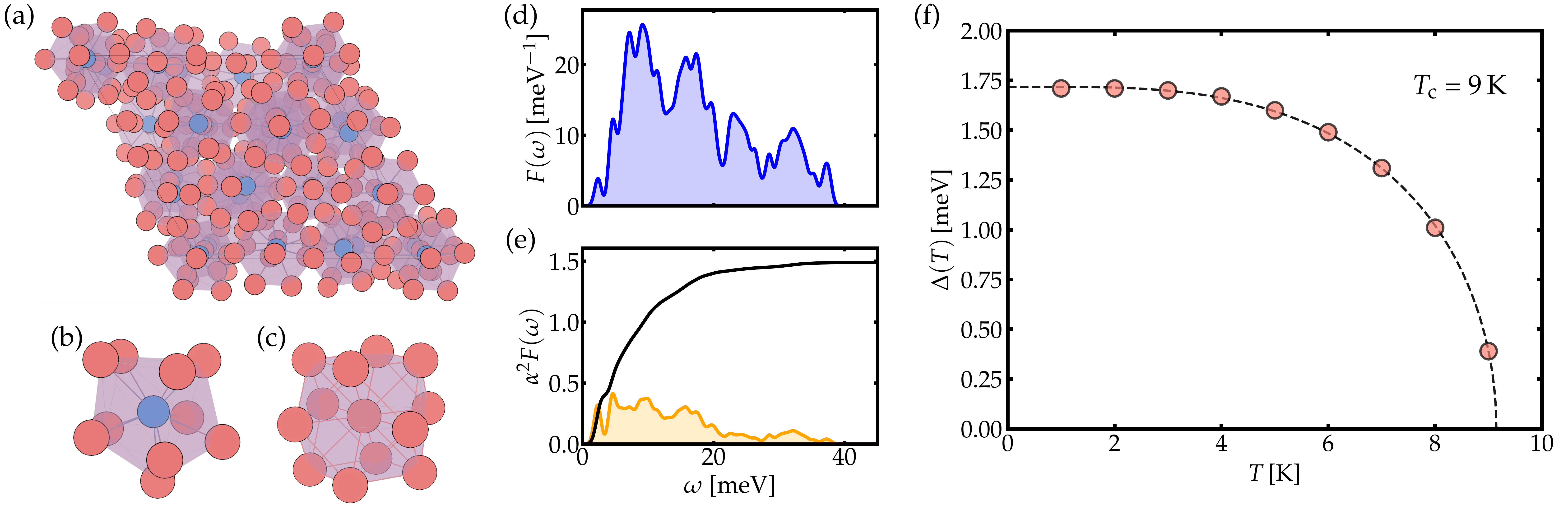}
    \caption{Crystal structure and el--ph properties of Mo$_8$Ga$_{41}$. (a) Conventional unit cell containing 147 atoms, with Mo and Ga atoms shown as blue and red spheres, respectively. (b) MoGa$_{10}$ polyhedra and (c) GaGa$_{12}$ cuboctahedra highlighting the characteristic local coordination environments. (d) Phonon density of states $F(\omega)$ (blue line; in states per simulation cell) and (e) Eliashberg spectral function $\alpha^2 F(\omega)$, shown as a solid orange line; the cumulative el--ph coupling parameter $\lambda(\omega)$ is shown as a solid black line. (f) Temperature dependence of the superconducting gap $\Delta(T)$ obtained by solving the isotropic Migdal--Eliashberg equations within the full-bandwidth formulation for $\mu^{*}=0.10$. The dashed line is a fit of $\Delta(T)=\Delta_0\tanh[\sqrt{a\,(T_{\mathrm{c}}/T-1)}]$ to the calculated points.}
    \label{fig:Mo8Ga41_elph}
\end{figure*}

Mo$_8$Ga$_{41}$ is an endohedral gallide cluster superconductor that crystallizes in the centrosymmetric rhombohedral $R\overline{3}$ space group~\cite{yvon1975}, with 147 atoms in the conventional cell. Its crystal structure consists of a complex Ga-rich framework in which the Mo atoms are surrounded by ten Ga nearest neighbors at relatively short Mo--Ga distances~\cite{yvon1975}. The connectivity of MoGa$_{10}$ polyhedra and Ga-centered cuboctahedra gives rise to a layered Ga substructure intertwined with distorted chains of alternating Mo and Ga atoms~\cite{yvon1975} (see Figs.~\ref{fig:Mo8Ga41_elph}(a)--\ref{fig:Mo8Ga41_elph}(c)). 

Superconductivity in Mo$_8$Ga$_{41}$ was first reported by Bezinge \textit{et al.} in 1984, with \tc{} = 9.7\,K~\cite{bezinge1984}. Since then, the nature of its superconducting ground state has remained under debate. Several studies have proposed a two-gap $s$-wave el--ph mechanism~\cite{verchenko2017, sirochi2019, neha2019, hu2020}, whereas others support a single superconducting gap on the Fermi surface~\cite{marcin2019,marcin2021,ghimire2024}. The strength of the pairing interaction also remains contested, with experimental evidence having been interpreted in favor of both weak- and strong-coupling superconductivity~\cite{verchenko2017,marcin2019,marcin2021,ghimire2024}.

In parallel, Mo$_8$Ga$_{41}$ has attracted interest as a candidate material for high-performance superconducting cables, owing to its favorable mechanical properties, large critical current density, and nearly isotropic upper critical fields~\cite{hu2026}; the latter is consistent with an isotropic superconducting state.

In this context, first-principles calculations are essential for clarifying the superconducting nature of Mo$_8$Ga$_{41}$. However, theoretical studies remain scarce and have so far been largely restricted to electronic-structure and phonon-dispersion calculations~\cite{verchenko2016, sirochi2019, neha2019}. While useful as baseline information, these quantities cannot alone provide decisive insight into the superconducting pairing mechanism. The key missing ingredient is a direct first-principles evaluation of the el--ph coupling, which has, until now, remained computationally demanding within conventional plane-wave implementations, even for the 49-atom primitive cell of Mo$_8$Ga$_{41}$.

To fill this gap, we computed the el--ph properties of Mo$_{8}$Ga$_{41}$ using our new implementation in the \fhiaims code, as shown in Figs.~\ref{fig:Mo8Ga41_elph}(d) and \ref{fig:Mo8Ga41_elph}(e). The calculations were initialized from the $R\overline{3}$-Mo$_{8}$Ga$_{41}$ structure (147 atoms) available in the \textsc{Materials Project}~\cite{horton2025} (mp-1195805). We then optimized the lattice parameters at fixed cell angles, together with all atomic degrees of freedom, until the maximum residual force component on each atom was below $10^{-4}$\,eV/\AA. The resulting relaxed structure agrees closely with experiment, with lattice parameters differing by at most 1\% from the reported experimental values~\cite{verchenko2019}.

We find no imaginary frequencies at the wave vectors commensurate with the 147-atom cell. The Eliashberg spectral function $\alpha^2F(\omega)$ is shown in Fig.~\ref{fig:Mo8Ga41_elph}(e). 
The cumulative el--ph coupling indicates that the dominant contribution to $\lambda$ arises from phonon modes below 20\,meV.
At the largest electronic broadening of our scan, $\sigma_{\mathrm{el}}=0.6$~eV, the total coupling constant is $\lambda=1.5$; smaller broadenings give larger couplings, up to $\lambda=2.0$ at $\sigma_{\mathrm{el}}=0.1$~eV (Sec.~\ref{sec:mo8ga41_methods}), so the coupling is strong throughout the scan and $\lambda=1.5$ is its lower end.

Solving the isotropic Migdal--Eliashberg equations~\cite{kogler2025} within the full-bandwidth formulation~\cite{lucrezi2024}, we compute the superconducting gap function as a function of temperature for values of the Morel--Anderson Coulomb pseudopotential $\mu^{*}$ between the typical values of 0.10 and 0.13. Over this range, \tc{} is 8--9\,K. For $\mu^{*}=0.10$, we obtain \tc{} = 9\,K and a zero-temperature gap $\Delta_0=1.72$\,meV (as shown in Fig.~\ref{fig:Mo8Ga41_elph}(f)), which gives $2\Delta_0/k_\mathrm{B} T_{\mathrm{c}} \simeq 4.4$. This ratio is  larger than the weak-coupling BCS value of 3.53 and therefore consistent with strong-coupling superconductivity. Our calculated zero-temperature gap and gap ratio agree very well with several experimental estimates for Mo$_8$Ga$_{41}$, which report $\Delta_0$ = 1.72--1.80\,meV and $2\Delta_0/k_\mathrm{B} T_{\mathrm{c}} \simeq 4.2$--$4.4$ from muon-spin relaxation/rotation spectroscopy and heat-capacity analyses~\cite{verchenko2017,marcin2019,marcin2021}.

To the best of our knowledge, no direct experimental determination of $\lambda$ is available for this compound. Verchenko \emph{et al.}~\cite{verchenko2016} estimated $\lambda$ from the difference between the experimental and calculated Sommerfeld coefficients of the electronic specific heat, obtaining $\lambda = 0.9$. This value also points to sizeable el--ph coupling and is qualitatively consistent with other experimental studies, which have inferred strong-coupling behavior mainly from heat-capacity anomalies and $\alpha$-model fits~\cite{verchenko2017, marcin2019, zhou2020, hu2020}. However, this semi-empirical procedure provides only an indirect estimate of $\lambda$ and should therefore be regarded as a rough measure of the coupling strength.

Our results therefore demonstrate that, when the el--ph coupling of ordered, stoichiometric Mo$_8$Ga$_{41}$ is evaluated within scalar-relativistic DFT, the compound indeed exhibits electronic states that couple strongly to phonons below 20\,meV. This finding provides a first-principles foundation for the strong-coupling interpretation suggested by several thermodynamic experiments.

\subsubsection{$\kappa$-(BEDT-TTF)$_2$Cu[N(CN)$_2$]Br}

As a second showcase we consider the organic charge-transfer salt $\kappa$-(BEDT-TTF)$_2$Cu[N(CN)$_2$]Br ($\kappa$-Br), which superconducts below \tc{} $\approx 11.6$\,K at ambient pressure and thus exhibits one of the highest transition temperatures of the BEDT-TTF family~\cite{Kini1990,Toyota2007,PowellMcKenzie2011,SingletonMielke2002}. Its crystal structure consists of conducting layers of BEDT-TTF dimers in the $\kappa$ packing motif, separated by insulating polymeric Cu[N(CN)$_2$]Br anion layers. Each dimer carries one hole, which results in a half-filled antibonding dimer band and a quasi-two-dimensional Fermi surface. Due to these properties, the compound lies on the metallic side of a bandwidth-controlled Mott transition, next to the antiferromagnetic insulator $\kappa$-(BEDT-TTF)$_2$Cu[N(CN)$_2$]Cl, and its phase diagram resembles that of the cuprates~\cite{Kanoda1997,Lefebvre2000,Kagawa2005,PowellMcKenzie2011}.

The pairing mechanism has been debated for three decades. Most experiments indicate a nodal, unconventional order parameter: nuclear magnetic resonance shows no Hebel--Slichter peak~\cite{Mayaffre1995}, the electronic specific heat follows a $T^2$ law~\cite{Taylor2007}, and field-angle-resolved specific heat points to a $d_{x^2-y^2}+s_\pm$ gap~\cite{Imajo2021}, although earlier specific-heat work argued for a fully gapped strong-coupling state~\cite{Elsinger2000}. On the theory side, spin-fluctuation pairing near the Mott transition is the prevailing picture~\cite{Schmalian1998,Kuroki2002,Guterding2016}. The role of phonons is less clear. Isotope effects in the $\kappa$-phase salts are small and ambiguous: $^{13}$C labeling of the central C=C bond has no effect on \tc{}~\cite{Carlson1992}, and the shifts upon deuteration are entangled with the chemical-pressure shift toward the Mott boundary and with cooling-rate effects~\cite{Kawamoto_deuterated_1997,Muller2002}. Superconductivity-induced phonon anomalies have been observed in Raman and neutron scattering~\cite{Pintschovius1997,Eldridge1998}, but can also arise from electronic correlations alone~\cite{MerinoMcKenzie2000}. Semi-empirical calculations for related BEDT-TTF salts give $\lambda\approx0.4$ and conclude that phonons are essential, with intermolecular lattice phonons coupling more strongly than intramolecular ones~\cite{Girlando2000,Girlando2002}, and quantum-chemical calculations for a single molecule give $\lambda\sim0.4$ from the intramolecular $A_g$ modes~\cite{Shumway1996}. All of these estimates rely on empirical input, and a parameter-free $\alpha^2F(\omega)$ has been missing.

A first-principles calculation of the el--ph coupling of $\kappa$-Br is demanding for several reasons. The orthorhombic $Pnma$ cell contains four formula units, i.e., 236 atoms (88~C, 64~H, 64~S, 12~N, 4~Cu, and 4~Br), and the molecular layers are weakly bound, with intermolecular modes at a few meV. The ethylene end groups of the BEDT-TTF molecules are disordered at high temperature and freeze in at a glass-like transition, so that sample properties depend on the cooling rate~\cite{Muller2002}. Finally, the proximity to the Mott transition implies electronic correlations beyond semilocal density-functional theory. So far, density-functional calculations have addressed the electronic structure and the parameters of low-energy models~\cite{Kandpal2009,Nakamura2009,Koretsune2014,Guterding2015,Shin2026}, dispersion-corrected crystal structures~\cite{Lazic2019}, and the $\Gamma$-point phonons of the related salt $\kappa$-(BEDT-TTF)$_2$Cu$_2$(CN)$_3$ without el--ph coupling~\cite{Dressel2016}.

The same properties make $\kappa$-Br a natural test for the present implementation: a large, low-symmetry, sparsely filled cell of light elements is the case for which a localized-orbital, real-space approach is most efficient. 
Here we calculate $\alpha^2F(\omega)$ and $\lambda$ for
$\kappa$-Br, demonstrating the integrated workflow for a
236-atom molecular crystal. We use the experimental 100\,K lattice parameters and relax the internal coordinates with the PBE functional;
all phonons and el--ph matrix elements are evaluated at $\Gamma$ of the 236-atom cell (Sec.~\ref{sec:kappabr_methods}). In the 100\,K X-ray structure of $\kappa$-Br~\cite{hiramatsu2015}, one of the two terminal ethylene groups of each BEDT-TTF molecule is conformationally disordered; we retained only its major component, so that all eight BEDT-TTF molecules in the unit cell adopt the eclipsed conformation, which corresponds to the low-temperature state of slowly cooled $\kappa$-Br (eclipsed occupation of 97(3)\% at 9\,K~\cite{wolter2007}).

\begin{figure}[h]
    \centering
    \includegraphics[width=\linewidth]{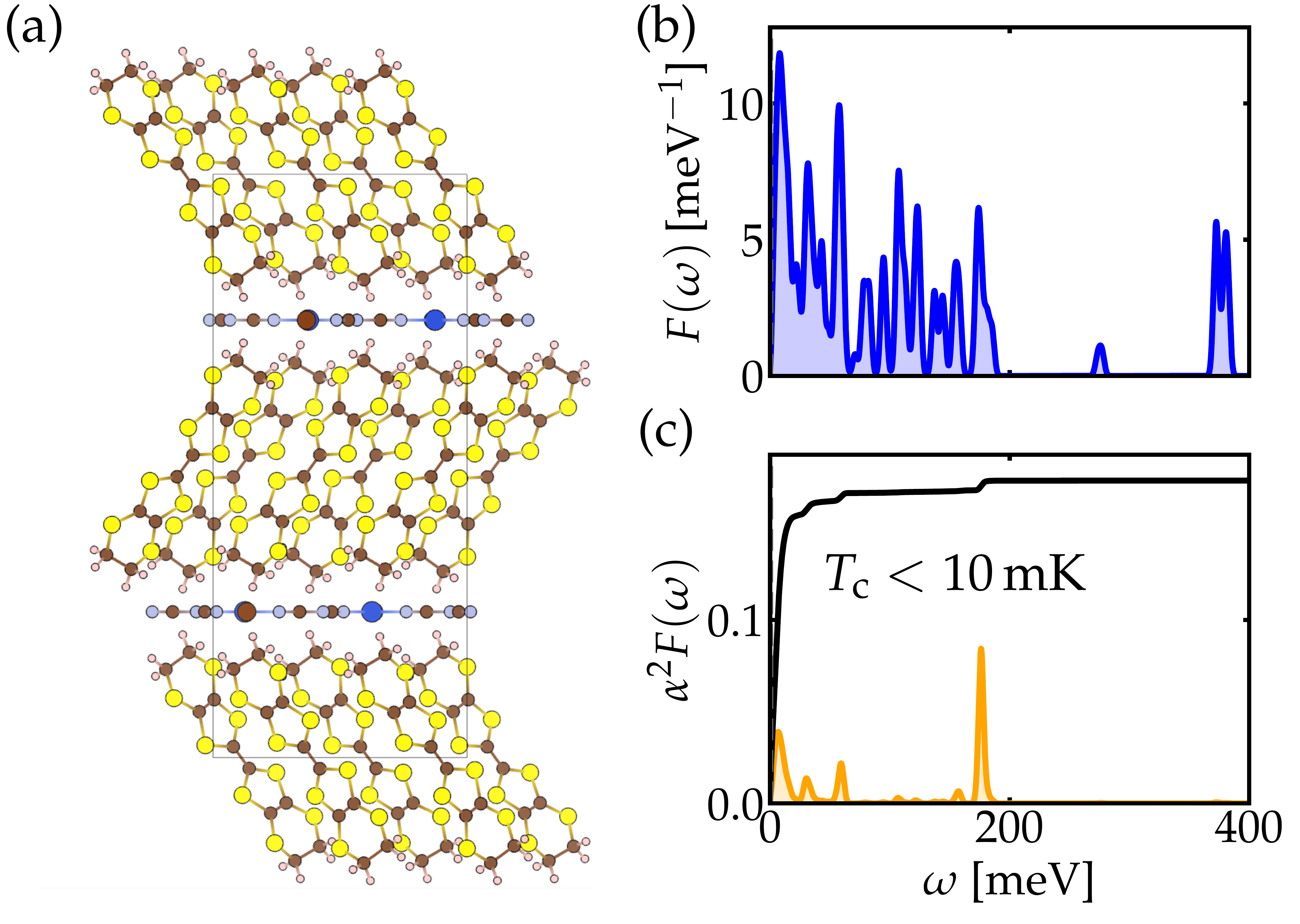}
    \caption{Crystal structure and el--ph properties of $\kappa$-(BEDT-TTF)$_2$Cu[N(CN)$_2$]Br. (a) Computational unit cell containing 236 atoms (C: brown, H: light pink, S: yellow, N: gray, Cu: blue, Br: dark brown, larger than C atoms). (b) Phonon density of states $F(\omega)$ (blue line; in states per simulation cell) and (c) Eliashberg spectral function $\alpha^2 F(\omega)$, shown as a solid orange line; the cumulative el--ph coupling parameter $\lambda(\omega)$ is shown as a solid black line. The spectra are obtained with the double-delta expression for $\sigma_{\mathrm{el}}=0.1$\,eV and a Gaussian phonon broadening of 2\,meV. For these parameters and $\mu^*=0.1$, the Allen--Dynes $T_\mathrm{c}$ is below 10\,mK.}
    \label{fig:kappaBr}
\end{figure}

The structure is dynamically stable at $\Gamma$, with no imaginary modes. The spectrum extends from 16\,cm$^{-1}$ (2\,meV) to the C--H stretching modes at 3084\,cm$^{-1}$, and about 100 modes lie below 100\,cm$^{-1}$, in the range of the intermolecular translations and librations [Fig.~\ref{fig:kappaBr}(b)]. The intramolecular modes are found in the expected ranges: the calculated modes cluster around 500, 898--925, and 1454--1495\,cm$^{-1}$, close to the Raman frequencies of 503, 892, and 1474\,cm$^{-1}$ of the $\nu_9(A_g)$, $\nu_{60}(B_{3g})$, and $\nu_3(A_g)$ modes~\cite{Eldridge1998,Maksimuk2001}.

The Eliashberg spectral function is shown in Fig.~\ref{fig:kappaBr}(c). With the double-delta expression (Eq.~\eqref{eq:allen}), we obtain $\lambda=0.12$--0.19 and $\omega_{\log}\approx 9$--14\,meV for electronic broadenings of 0.1--0.3\,eV. 
The coupling is dominated by the low-frequency intermolecular modes: 70--80\% of $\lambda$ comes from modes below 12\,meV ($\sim$100\,cm$^{-1}$) and about 45\% from modes below 6\,meV, whereas the intramolecular modes above 60\,meV, including the C=C stretching modes, contribute less than 10\%. This agrees qualitatively with the conclusion of Girlando \emph{et al.} that lattice phonons dominate~\cite{Girlando2002}, but the total coupling is smaller than their estimate by a factor of two to three.

With $\mu^*=0.1$, the Allen--Dynes equation gives \tc{} below 10\,mK for all broadenings and for both expressions. Reproducing the experimental \tc{} of 11.6\,K with $\omega_{\log}\approx10$--15\,meV would require $\lambda\approx1.0$--1.2, five to ten times the calculated value. A discrepancy of this size is well beyond what refinements of the calculation can account for, such as a sampling of phonon wave vectors beyond the $\Gamma$ point of the 236-atom cell or a dispersion correction for the low-frequency modes. It is also beyond the reach of electronic correlations, which are absent at the PBE level and can renormalize the el--ph coupling close to the Mott transition~\cite{MerinoMcKenzie2000}. A subsidiary role of phonons in an unconventional pairing channel, which an isotropic calculation does not address, is not excluded. As the source of pairing, however, the el--ph coupling obtained at the level of semilocal DFT is an order of magnitude too weak, consistent with the prevailing view of unconventional pairing for this class of materials.

\section{Summary}
\label{sec:summary}
We have presented the first implementation of phonon-mediated superconductivity calculations in the all-electron electronic-structure code \fhiaims. Building on the existing el--ph coupling framework, it computes phonon linewidths, the el--ph coupling constant, and $T_\mathrm{c}$ from the Allen--Dynes modified McMillan equation, and its Eliashberg spectral function can serve as input for isotropic Migdal--Eliashberg calculations. By integrating the entire workflow directly within \fhiaims, the implementation avoids the need to export large Hamiltonian and perturbation matrices, reducing memory usage and disk I/O while improving the practicality of finite-difference el--ph calculations for large atomistic systems. 
The present implementation samples phonons at the wave vectors commensurate with the simulation cell, without interpolation, and evaluates isotropic superconducting properties. The results retain a dependence on electronic broadening, which must be assessed together with electronic and phonon sampling. This implementation provides a foundation for further developments, e.g., interpolation of the sampled el--ph coupling and anisotropic Eliashberg calculations.

The numerical behavior was examined using elemental niobium in supercells containing up to 216 atoms. For the same phonon wave vectors, \fhiaims reproduces the QE values of $\lambda$ and $\omega_{\log}$ to within about 3\% and 5\%, and both calculations recover the principal energy scales of the tunneling-derived Eliashberg spectrum. Both codes overestimate \tc{} by a similar margin, as expected for a purely el--ph description of Nb that omits spin fluctuations, while the supercell and broadening series delimit the numerical accuracy of the present benchmark.

Two showcase applications address cells beyond the size of typical first-principles el--ph calculations. For the 147-atom conventional cell of Mo$_8$Ga$_{41}$, we obtain $\lambda=1.5$ and, from the isotropic Migdal--Eliashberg equations, $T_\mathrm{c}=8$--9~K and $2\Delta_0/k_\mathrm{B}T_\mathrm{c}\simeq4.4$, in good agreement with heat-capacity and muon-spin measurements and supporting the strong-coupling interpretation. For the 236-atom cell of the organic charge-transfer salt $\kappa$-(BEDT-TTF)$_2$Cu[N(CN)$_2$]Br, we provide the first parameter-free Eliashberg function of a $\kappa$-(BEDT-TTF)$_2X$ salt. The coupling stems mainly from intermolecular modes below 12~meV, in qualitative agreement with semi-empirical work, but the total $\lambda=0.12$--0.19 is five to ten times smaller than required for $T_\mathrm{c}\approx11.6$~K. Electron--phonon coupling at the level of semilocal DFT is thus too weak to be the source of pairing, in line with the prevailing view of unconventional superconductivity in this family. The two systems span strongly coupled intermetallics and weakly coupled molecular crystals, and in both, the calculation provides a coupling strength that so far was available only from semi-empirical estimates.

Beyond providing a new capability for the \fhiaims community, this work establishes the computational infrastructure required for future developments in first-principles superconductivity. In particular, the present implementation naturally complements the existing real-space DFPT framework in \fhiaims~\cite{shang_lattice_2017}, providing a pathway towards fully $\mathbf{q}$-resolved el--ph calculations, anisotropic Migdal--Eliashberg theory, and superconducting density-functional theory. More broadly, the combination of an all-electron localized basis, efficient finite-difference workflows, and the ability to treat periodic solids, surfaces, interfaces, and finite clusters within a unified framework opens new opportunities for investigating superconductivity in structurally and compositionally complex materials that remain challenging for existing methodologies.

\section{Computational details}

\label{sec:methods}

\subsection{Niobium}
\label{sec:nb_methods}

The Nb benchmark uses the one-atom primitive cell of bcc Nb at a fixed conventional cubic lattice parameter of 3.30876~\AA\ in both codes. 
Electronic sampling is reported through the primitive-equivalent mesh dimension $n_k$. For both \fhiaims and QE, we use the Allen--Dynes expression [Eq.~\eqref{eq:allen_dynes}] with $\mu^*=0.13$. Electronic DOS values are reported per atom and per spin. The two codes also differ in their Fermi-level convention: \fhiaims retains the SCF chemical potential and evaluates the DOS and double-delta weights at this chemical potential with the el--ph width $\sigma_{\mathrm{el}}$, whereas QE recalculates the Fermi level for each el--ph broadening and also uses that broadening for the DOS and double-delta weights.

\paragraph{\fhiaims}
The calculations used non-spin-polarized PBE with scalar-relativistic atomic ZORA and the 2020 \texttt{lightdense} basis and numerical settings~\cite{blum_ab_2009}. The primitive cell was repeated $n\times n\times n$, with $n=2$--6 (8--216 atoms). Electronic meshes were unshifted and symmetry reduced; an $m\times m\times m$ supercell mesh corresponds to $n_k=n m$. The largest-cell reference uses a $7\times7\times7$ supercell mesh ($n_k=42$).

The SCF convergence thresholds were $10^{-6}$~eV for total energy, $10^{-4}$~eV for the eigenvalue sum, $10^{-5}$ for the density criterion, and $10^{-5}$~eV/\AA\ for forces. Gaussian SCF occupations of width 0.10~eV are used in Figs.~\ref{fig:smear-kmesh-convergence} and~\ref{fig:a2F-kmesh-convergence}; Fig.~S3 of the SM compares SCF occupation widths of 0.10 and 0.05~eV. Central finite differences used displacements of 0.001~\AA, displacement symmetry with a position tolerance of $10^{-4}$~\AA, and an acoustic sum rule applied to the Hessian. Figures~\ref{fig:smear-kmesh-convergence} and~\ref{fig:a2F-kmesh-convergence} use the HGT elements $\tilde{g}^{\mathrm{HGT}}$ [Eq.~\eqref{eq:HGT}]~\cite{maurer_ab_2016}; Fig.~S6
of the SM compares these with $\tilde{g}$. All eigenstates of the chosen basis were calculated.

The el--ph Gaussian standard deviation $\sigma_{\mathrm{el}}$ ranged from 0.05 to 0.40~eV in 0.05~eV steps; the main figures use DD with $\sigma_{\mathrm{el}}=0.20$~eV. The electronic DOS was evaluated at the chemical potential with the same Gaussian width, per spin and per simulation cell, and divided by the number of atoms for plotting. 

The displayed phonon spectra use a Gaussian standard deviation of 1~meV and an output grid from 0 to 0.5~eV in 0.1~meV steps. Modes at or below 2~meV and identified rigid translations were excluded from the spectral analysis and mode moments. We evaluate $\lambda$, $\omega_{\log}$, and $\bar{\omega}_2$ from the discrete mode sums of Eqs.~\eqref{eq:lambda_modes} and~\eqref{eq:spectral_moments}; \tc{} then follows from Eq.~\eqref{eq:allen_dynes}.

\paragraph{Quantum ESPRESSO}
The plane-wave reference calculations were performed with QE~\cite{giannozzi_quantum_2009,giannozzi_advanced_2017}, using the PBE exchange--correlation functional~\cite{perdew1996} and the scalar-relativistic optimized norm-conserving Vanderbilt pseudopotential (ONCV)~\cite{ONCV1, ONCV2} of the standard-accuracy PseudoDojo table~\cite{PseudoDojo}, which treats the Nb $4s$, $4p$, $4d$, and $5s$ states (13 electrons) as valence. Kinetic-energy cutoffs of 90 and 360\,Ry were used for the wave functions and the charge density, respectively. The Brillouin zone was sampled on unshifted, $\Gamma$-centered $n_k\times n_k\times n_k$ Monkhorst--Pack meshes~\cite{monkhorst1976} with $n_k=12$--48 in steps of 2, using first-order Methfessel--Paxton occupations~\cite{MP-smearing} of width 0.01\,Ry and a self-consistency threshold of $10^{-10}$\,Ry.

Dynamical matrices and the self-consistent first-order potentials were obtained from density-functional perturbation theory (DFPT)~\cite{DFPT} on a $6\times6\times6$ $\mathbf{q}$ grid (16 irreducible points), matching the wave vectors represented by the largest \fhiaims supercell, with a convergence threshold of $10^{-16}$. For each $n_k$, the ground state, the phonons, and the el--ph matrix elements were computed on the same electronic mesh, and the Fermi-surface sum of Eq.~\eqref{eq:allen} was performed directly on that mesh, without interpolation. The broadening parameter was scanned from 0.001 to 0.050\,Ry in steps of 0.001\,Ry. The QE results shown here use the electronic broadening parameter $d=0.022$\,Ry ($\approx0.299$\,eV), which corresponds to a Gaussian standard deviation $d/\sqrt{2}\approx0.212$\,eV; the closest available \fhiaims standard deviation, $\sigma_{\mathrm{el}}=0.20$\,eV, is used for comparison. The QE results use a Gaussian of standard deviation of 0.731 meV for the phonon smearing parameter.

\subsection{Mo$_8$Ga$_{41}$}
\label{sec:mo8ga41_methods}

All calculations for Mo$_8$Ga$_{41}$ were performed with \fhiaims for the 147-atom conventional (hexagonal) cell, using non-spin-polarized PBE~\cite{perdew1996}, scalar-relativistic atomic ZORA, and the same \texttt{lightdense} species settings as for Nb~\cite{blum_ab_2009}, which give 4281 basis functions. Core states with eigenvalues below $-200$\,eV were kept frozen during the self-consistency cycle~\cite{yu2021}. Gaussian occupations of width 0.10\,eV were used throughout, and the SCF convergence thresholds were $10^{-9}$\,eV for the total energy, $10^{-3}$\,eV for the eigenvalue sum, and $10^{-8}$ for the density criterion. Starting from the Materials Project structure~\cite{horton2025}, the lattice parameters and all atomic positions were optimized at fixed cell angles and without symmetry constraints, using the trust-radius BFGS algorithm and the analytical stress tensor~\cite{knuth2015}, on a $5\times5\times4$ $\mathbf{k}$ grid, until all force components were below $10^{-4}$\,eV/\AA. The relaxed cell has $a=14.158$\,\AA\ and $c=15.157$\,\AA.

Phonons and el--ph matrix elements were evaluated at $\Gamma$ of this cell from central finite differences with displacements of 0.001\,\AA, with the acoustic sum rule applied to the Hessian, the HGT elements $\tilde{g}^{\mathrm{HGT}}$ [Eq.~\eqref{eq:HGT}], and all eigenstates of the basis. Displacement symmetry was used with a position tolerance of $10^{-4}$\,\AA. At this tolerance, spglib~\cite{togo2024} identifies six space-group operations, namely the inversion combined with the three centering translations of the hexagonal cell; the threefold axis of $R\overline{3}$, which the relaxed structure fulfills only to within $3\times10^{-3}$\,\AA, is not used. The resulting 27 representative atoms require 147 displaced self-consistent calculations instead of 882.

The electronic states were sampled on an unshifted $5\times5\times4$ $\mathbf{k}$ grid (51 irreducible points). The electronic broadening $\sigma_{\mathrm{el}}$ was scanned from 0.1 to 0.6\,eV in steps of 0.1\,eV, retaining electronic transitions up to 2.4\,eV. All reported results use the double-delta expression [Eq.~\eqref{eq:allen}] with $\sigma_{\mathrm{el}}=0.6$\,eV. The calculated $\lambda$ decreases monotonically with $\sigma_{\mathrm{el}}$, from 2.0 at 0.1\,eV to 1.46 at 0.6\,eV, and the share of $\lambda$ that stems from pairs of states at equal energy (the $\mathbf{q}=0$ intraband terms and degenerate states) drops from 7\% to below 2\%. We therefore report the largest broadening of the smearing scan, which gives the smallest $\lambda$ and is thus conservative with respect to the strong-coupling conclusion.
Repeating the complete calculation on an $8\times8\times7$ grid (226 irreducible points) lowers $\lambda$ by 3\% and raises $\omega_{\log}$ by 4\%. On 960 cores (AMD EPYC 9654), the complete phonon and el--ph calculation took $1.0\times10^{4}$ core hours for the $5\times5\times4$ grid and $4.0\times10^{4}$ core hours for the $8\times8\times7$ grid.

The Eliashberg function was constructed from all 438 non-translational modes, with each delta function replaced by a Gaussian of standard deviation 0.5\,meV on a frequency grid with a spacing of 0.1\,meV. The isotropic Migdal--Eliashberg equations were solved on the imaginary axis with \textsc{IsoME}~\cite{kogler2025} in the full-bandwidth (variable-DOS) formulation with a self-consistent update of the chemical potential~\cite{lucrezi2024}. The electronic DOS entering these equations was obtained with the tetrahedron method on the $5\times5\times4$ $\mathbf{k}$ grid with an energy spacing of 5\,meV. The Matsubara cutoff was 5\,eV; energy integrations were cut off at 5\,eV, and at 2\,eV for the energy shift and the chemical-potential update. The Coulomb interaction was described by the Morel--Anderson pseudopotential, with $\mu^*=0.10$ and 0.13 rescaled to the Matsubara cutoff ($\mu^*_{\mathrm{ME}}=0.195$ and 0.355)~\cite{kogler2025}. The equations were solved for temperatures from 1\,K upward in steps of 1\,K, with a convergence threshold of $10^{-4}$ for the gap; a temperature was assigned to the normal state once the gap fell below 0.1\,meV. \tc{} and $\Delta_0$ were obtained by fitting $\Delta(T)=\Delta_0\tanh\!\big[\sqrt{a\,(T_{\mathrm{c}}/T-1)}\big]$ to the calculated gaps.

\subsection{$\kappa$-Br}
\label{sec:kappabr_methods}
The calculations for $\kappa$-Br used the orthorhombic 236-atom cell at the lattice parameters of the 100\,K X-ray structure, $a=12.897$, $b=29.651$, and $c=8.483$\,\AA~\cite{hiramatsu2015}, with the same level of theory, species and numerical settings, displacement amplitude, acoustic sum rule, and matrix elements as for Mo$_8$Ga$_{41}$ (Sec.~\ref{sec:mo8ga41_methods}); the basis comprises 3104 functions. Starting from the major (eclipsed) component of the experimental structure, the internal coordinates were relaxed at fixed lattice parameters until all force components were below $10^{-4}$\,eV/\AA; the relaxed structure retains the full $Pnma$ symmetry.

Phonons and el--ph matrix elements were evaluated at $\Gamma$ of this cell, where the eight space-group operations reduce the 1416 displaced self-consistent calculations to 191 (33 representative atoms). The electronic states were sampled on an unshifted $5\times3\times8$ $\mathbf{k}$ grid (61 irreducible points), with $\sigma_{\mathrm{el}}$ scanned from 0.05 to 0.5\,eV in steps of 0.05\,eV and electronic transitions retained up to 2.0\,eV; single-delta linewidths were evaluated at zero electronic temperature. The reported $\lambda$ and $\omega_{\log}$ are discrete-mode sums over the 705 non-translational modes [Eqs.~\eqref{eq:lambda_modes} and~\eqref{eq:spectral_moments}], and \tc{} follows from Eq.~\eqref{eq:allen_dynes} with $\mu^*=0.10$. A $4\times2\times6$ grid (28 irreducible points) changes $\lambda$ by at most 3\% and $\omega_{\log}$ by less than 0.5\%. The spectra in Fig.~\ref{fig:kappaBr} use $\sigma_{\mathrm{el}}=0.1$\,eV and a Gaussian phonon broadening of 2\,meV. On 960 cores, the complete phonon and el--ph calculation for the $5\times3\times8$ grid took $1.2\times10^{4}$ core hours.

\section*{Author contributions}
CLB and PNF contributed equally to this work.
CH, PNF, CLB, and RJM conceived the project.
CLB and CH developed the implementation in \fhiaims.
CLB, PNF, and EK performed the calculations, convergence tests, and benchmarks.
CH and RJM supervised the work.
All authors discussed the results and contributed to writing the manuscript.

\section*{Conflicts of interest}
The authors declare no conflict of interest.

\section*{Code availability}
The implementation is part of FHI-aims from release 261216 onward, available at \url{https://fhi-aims.org}; its keywords are documented in the FHI-aims manual.

\section*{Acknowledgements}

We thank Michael Hutcheon for helpful discussions. PNF acknowledges support from the Austrian Science Fund (FWF) under project DOI 10.55776/ESP8588124. CH acknowledges support from the Austrian Science Fund (FWF) under project DOI 10.55776/PAT1157425. EK acknowledges support from the Enterprise Science Fund of Intellectual Ventures. RJM acknowledges funding through an Alexander von Humboldt Professorship, awarded by the Alexander von Humboldt Foundation and funded by the German Federal Ministry of Research, Technology and Space (BMFTR). Computational resources were provided by the Cluster of the Graz University of Technology and the Austrian Scientific Computing clusters (Musica and ASC5), and UK's HEC Materials Chemistry Consortium, which is funded by EPSRC (EP/X035859), through which this work used the ARCHER2 UK National Supercomputing Service (http://www.archer2.ac.uk).

%%%REFERENCES%%%
\bibliography{references}
\bibliographystyle{apsrev4-2}

\end{document}

\title{$T_{\text{c}}$ from real space: first-principles electron–phonon superconductivity in FHI-aims}

\author{Connor L. Box  \orcidlink{0000-0001-7575-7161} \P}
\email{clb228@cam.ac.uk}
\affiliation{Yusuf Hamied Department of Chemistry, University of Cambridge, Cambridge CB2 1EW, United Kingdom}

\author{Pedro N. Ferreira  \orcidlink{0000-0002-1135-0570} \P}
\email{nunesferreira@tugraz.at}
\affiliation{Institute of Theoretical and Computational Physics,
Graz University of Technology, NAWI Graz, 8010 Graz, Austria}

\author{Eva Kogler \orcidlink{0000-0003-3465-8954}}
\affiliation{Institute of Theoretical and Computational Physics,
Graz University of Technology, NAWI Graz, 8010 Graz, Austria}

\author{Reinhard J. Maurer \orcidlink{0000-0002-3004-785X}}
\affiliation{Faculty of Physics, University of Vienna, Kolingasse 14{--}16, 1090 Vienna, Austria}
\affiliation{Institute of Physical Chemistry, Georg-August University, Göttingen 37077, Germany}
\affiliation{Max-Planck-Institute for Multidisciplinary Sciences, Göttingen 37077, Germany}

\author{Christoph Heil \orcidlink{0000-0001-9693-9183}}
\email{christoph.heil@tugraz.at}
\affiliation{Institute of Theoretical and Computational Physics,
Graz University of Technology, NAWI Graz, 8010 Graz, Austria}

%\date{\today} % It is always \today, today,
\maketitle

\begingroup
\renewcommand{\thefootnote}{\P}
\footnotetext[3]{These authors contributed equally to this work.}
\endgroup

\tableofcontents

\clearpage

\section{Survey of finite-difference electron-phonon coupling implementations}
\begin{table}[H]
\caption{Representative finite-difference el--ph approaches. AO: atomic orbitals; NAO: numeric
atom-centered orbitals; PW: plane waves; PAO: projected pseudo-atomic orbitals; PP:
norm-conserving pseudopotentials; PAW: projector augmented waves; AE: all-electron; ME:
Migdal--Eliashberg; ZPR: zero-point renormalization. Arrows in the el--ph workflow column indicate data passed between software
components. \emph{Direct} denotes evaluation at the phonon wave vectors commensurate with the
displaced cell, without el--ph interpolation. \emph{Min.\ image} denotes supercell potential derivatives mapped onto the primitive cell with the minimal-image convention and matrix elements evaluated on dense primitive-cell grids, exact for wave vectors commensurate with the supercell. Systems are given as the number of atoms in the
primitive cell of the modelled structure / in the cell in which atoms are displaced. The first
number sets the number of phonon branches and, up to point-group symmetry, of inequivalent
displacements; the second sets the phonon wave vectors sampled directly and the size of each
displaced self-consistent calculation.}
\label{tab:finite_difference_epc}
\begingroup
\small
\setlength{\tabcolsep}{3pt}
\renewcommand{\arraystretch}{1.18}
\begin{tabular}{@{}>{\raggedright\arraybackslash}p{0.145\textwidth}>{\raggedright\arraybackslash}p{0.085\textwidth}>{\raggedright\arraybackslash}p{0.105\textwidth}>{\raggedright\arraybackslash}p{0.16\textwidth}>{\raggedright\arraybackslash}p{0.13\textwidth}>{\centering\arraybackslash}p{0.05\textwidth}>{\centering\arraybackslash}p{0.08\textwidth}>{\raggedright\arraybackslash}p{0.155\textwidth}@{}}
\toprule
 & & & & & \multicolumn{2}{c}{Atoms} & \\
\cmidrule(lr){6-7}
Implementation & Basis; potential & Interpolation & el--ph workflow & System & prim. & displ. & Application \\
\midrule
\multirow[t]{3}{=}{ATK; Gunst \emph{et~al.} (2016)~\cite{gunst_epc_2016}} & \multirow[t]{3}{=}{AO; PP} & \multirow[t]{3}{=}{AO} & \multirow[t]{3}{=}{Within ATK} & Graphene & 2 & 242 & Carrier mobility \\
 & & & & Silicene & 2 & 162 & Carrier mobility \\
 & & & & MoS$_2$ & 3 & 243 & Carrier mobility \\[4pt]
SIESTA; Ordej\'on \emph{et~al.} (2017)~\cite{ordejon_rubrene_2017} & AO; PP & Direct & SIESTA calculations $\to$ molecular-model couplings & Rubrene & 140\textsuperscript{a} & 280 & Couplings for charge-transport models \\[4pt]
\multirow[t]{2}{=}{VASP; Engel \emph{et~al.} (2020)~\cite{engel_paw_2020}} & \multirow[t]{2}{=}{PW; PAW} & \multirow[t]{2}{=}{Wannier} & \multirow[t]{2}{=}{Within VASP} & Diamond & 2 & 128--432 & Band-gap ZPR \\
 & & & & Tetrahedral semiconductors\textsuperscript{b} & 2 & 128--250 & Band-gap ZPR \\[4pt]
\multirow[t]{2}{=}{EPW--VASP (2026)~\cite{radevych_epw_vasp_2025}} & \multirow[t]{2}{=}{PW; PAW} & \multirow[t]{2}{=}{Wannier} & \multirow[t]{2}{=}{VASP $\to$ EPW} & MgB$_2$ & 3 & 432 & Superconductivity (anisotropic ME) \\
 & & & & Cubic BN & 2 & 432 & Carrier mobility \\[4pt]
 \multirow[t]{3}{=}{VASP + phelel; Chaput \emph{et~al.} (2026)~\cite{chaput_thermoelectric_2026}\textsuperscript{e}} & \multirow[t]{3}{=}{PW; PAW} & \multirow[t]{3}{=}{Min.\ image} & \multirow[t]{3}{=}{VASP $\to$ phelel $\to$ VASP} & PbTe, PbSe & 2 & 64--512 & Thermoelectric transport ($ZT$) \\
 & & & & Mg$_2X$ ($X$ = Si, Ge, Sn) & 3 & 96--768 & Thermoelectric transport \\
 & & & & Ni$X$Sn ($X$ = Ti, Zr, Hf) & 3 & 96--768 & Thermoelectric transport \\[4pt]
\multirow[t]{2}{=}{ElePhAny (2026)~\cite{poliukhin_elephany_2026}} & \multirow[t]{2}{=}{PW; PP} & \multirow[t]{2}{=}{Wannier} & \multirow[t]{2}{=}{Electronic-structure code $\to$ ElePhAny $\to$ EPW} & Si & 2 & 16--128 & Mobility (PBE to $G_0W_0$) \\
 & & & & GaAs & 2 & 16--128 & Mobility \\[6pt]
SIESTA; Guzman \emph{et~al.} (2026)~\cite{guzman_oxide_2026}\textsuperscript{c} & AO; PP & AO & Within SIESTA & LaAlO$_3$/SrTiO$_3$ slab & 120 & 1080 & Interface phonon linewidths \\[4pt]
PAOFLOW (2026)~\cite{nardelli_paoflow_epc_2026} & PW; PP & PAO & Quantum ESPRESSO $\to$ PAOFLOW & Pb & 1 & 8--64\textsuperscript{d} & Superconductivity, transport \\
\midrule
\multirow[t]{3}{=}{FHI-aims (this work)} & \multirow[t]{3}{=}{NAO; AE} & \multirow[t]{3}{=}{Direct} & \multirow[t]{3}{=}{Within FHI-aims} & Nb & 1 & 8--216 & Superconductivity (Allen--Dynes) \\
 & & & & Mo$_8$Ga$_{41}$ & 49 & 147\textsuperscript{a} & Superconductivity (isotropic ME) \\
 & & & & $\kappa$-Br & 236 & 236 & Superconductivity (Allen--Dynes) \\
\bottomrule
\end{tabular}
\par\smallskip
{\footnotesize\raggedright
\textsuperscript{a}\,Conventional cells: orthorhombic rubrene is base-centered (four molecules, two per primitive cell); Mo$_8$Ga$_{41}$ is treated in the hexagonal setting of its rhombohedral lattice.\\
\textsuperscript{b}\,AlAs, AlP, AlSb, BN, GaN, GaP, Si and SiC.\\
\textsuperscript{c}\,Implementation not yet published in detail.\\
\textsuperscript{d}\,Finite-difference route, validated against DFPT; the superconducting and transport results use DFPT.\\
\textsuperscript{e}\,Minimal-image mapping of the supercell potential derivatives introduced for band-gap ZPR in Ref.~\cite{engel_zpr_paw_2022}.\par}
\endgroup
\end{table}

\section{Extended theory}
\subsection{Migdal--Eliashberg theory}

Eliashberg theory~\cite{migdal1958,eliashberg1960} offers a microscopic, many-body perturbation approach for describing superconducting properties. Within the Nambu-Gor'kov formalism~\cite{Gorkov1957, Nambu}, the superconducting state is described by a $2 \times 2$ matrix Green's function:

\begin{equation}
\hat{G}_{n\mathbf{k}}(\tau) = -\left[\begin{smallmatrix}
\langle \hat{T}_{\tau} \hat{c}_{n\mathbf{k}\uparrow}(\tau)\, \hat{c}^{\dagger}_{n\mathbf{k}\uparrow}(0) \rangle &
\langle \hat{T}_{\tau} \hat{c}_{n\mathbf{k}\uparrow}(\tau)\, \hat{c}_{n,-\mathbf{k}\downarrow}(0) \rangle \\[4pt]
\langle \hat{T}_{\tau} \hat{c}^{\dagger}_{n,-\mathbf{k}\downarrow}(\tau)\, \hat{c}^{\dagger}_{n\mathbf{k}\uparrow}(0) \rangle &
\langle \hat{T}_{\tau} \hat{c}^{\dagger}_{n,-\mathbf{k}\downarrow}(\tau)\, \hat{c}_{n,-\mathbf{k}\downarrow}(0) \rangle
\end{smallmatrix}\right],
\end{equation}
where $\hat{c}^{\dagger}_{n,\mathbf{k}\uparrow}$ ($\hat{c}_{n,-\mathbf{k}\downarrow}$) is the creation (annihilation) operator for an electron with band index $n$, momentum $\mathbf{k}$ ($-\mathbf{k}$), and spin up (down). $\hat{T}_{\tau}$ is the
imaginary-time ordering operator and $\langle \dots \rangle$ denotes the expectation value in the grand-canonical ensemble.
The diagonal elements describe the normal state, while the off-diagonal elements describe the creation and annihilation of superconducting Cooper pairs.

In this subsection we set $\hbar=1$, so phonon and Matsubara frequencies are expressed in energy units and imaginary time in inverse-energy units. Temperature is kept in kelvin, with $\beta=(k_{\mathrm B}T)^{-1}$.

$\hat{G}_{n\mathbf{k}}(\tau)$ is antiperiodic in imaginary time $\tau$ under a shift by $\beta$: $\hat{G}_{n\mathbf{k}}(\tau+\beta)=-\hat{G}_{n\mathbf{k}}(\tau)$. Its Fourier transform is given by:
\begin{equation}
    \hat{G}_{n\mathbf{k}}(\tau) = \frac{1}{\beta} \sum_j e^{-i\omega_j\tau} \hat{G}_{n\mathbf{k}}(i\omega_j).
\end{equation}
where $\omega_j = (2j+1)\pi/\beta$ are fermionic Matsubara frequencies with integer $j$.

$\hat{G}_{n\mathbf{k}}(i\omega_j)$ is related to the bare Green's function $\hat{G}_{n\mathbf{k}}^{0}(i\omega_j)$ via the self-energy $\hat{\Sigma}_{n\mathbf{k}}(i\omega_j)$ through Dyson's equation:

\begin{equation}
    \hat{G}_{\nk}^{-1}(i\wj) = \hat{G}_{\nk}^{0^{-1}}(i\wj) - \hat{\Sigma}_{\nk}(i\wj) ~.
    \label{eq:Dyson}
\end{equation}

The self-energy $\hat{\Sigma}_{n\mathbf{k}}(i\omega_j)$ can be decomposed in terms of Pauli matrices:

\begin{equation}
\label{eq:Sigma_decomp}
    \hat{\Sigma}_{\nk}(i\wj) = i \wj \left[ 1 - Z_{\nk}(i\wj) \right] \hat{\tau}_0 \\
    + \chi_{\nk}(i\wj)\hat{\tau}_3 + \phi_{\nk}(i\wj)\hat{\tau}_1~,
\end{equation}
where $Z_{n\mathbf{k}}$, $\chi_{n\mathbf{k}}$, and $\phi_{n\mathbf{k}}$ are the 
mass renormalization function, the shift in the Kohn-Sham eigenenergies 
$\varepsilon_{n\mathbf{k}}$, and the anomalous self-energy, respectively. 

Applying Migdal's theorem~\cite{migdal1958} by neglecting vertex corrections for the electron-phonon interaction, and using the GW approximation~\cite{Hedin1965, Hybertsen1986} for Coulomb interactions, one arrives at another expression for the self-energy: 
\begin{equation}
\label{eq:Sigma}
	\hat{\Sigma}_{\nk}(i\wj)
	= -\frac{1}{\beta} \sum_{mj\prime}\int\frac{d\mathbf{q}}{\Omega_{\mathrm BZ}} \hat{\tau}_3 \hat{G}_{\mkp}(i\wjp)
	\hat{\tau}_3 \bigg[ \sum_{\nu} |g_{mn}^{\nu}(\mathbf{k},\mathbf{q})|^2 D_{\mathbf{q}\nu}(i\wj-i\wjp)+\Wnkwj \bigg]~,
\end{equation}
where $\hat{\tau}_{1,2,3}$ denote Pauli matrices and $\hat{\tau}_0$ is the identity, $\Wnkwj$ dynamically screened Coulomb interactions, $g_{mn}^{\nu}(\mathbf{k},\mathbf{q})$ the screened electron--phonon coupling matrix elements of main-text Eq.~7, and $D_{\mathbf{q}\nu}(i\wj-i\wjp)$ the full phonon propagator. 
Typical simplifications of Eq.~\ref{eq:Sigma} include replacing $\Wnkwj$ by a static screened Coulomb interaction $W_{\nk,\mkp}$, and $D_{\mathbf{q}\nu}(i\wj-i\wjp)$ by the propagator of harmonic phonons with the adiabatically screened frequencies $\omega_{\mathbf{q}\nu}$ obtained from DFT:
\begin{equation}
D^{0}_{\mathbf{q}\nu}(i\omega_j - i\omega_{j'})
= -\, \frac{2\omega_{\mathbf{q}\nu}}
{(\omega_j - \omega_{j'})^{2} + \omega_{\mathbf{q}\nu}^{2}} \, .
\end{equation}

The anisotropic Eliashberg spectral function $\alpha^{2} F_{n\mathbf k,m\mathbf {k+q}}(\omega)$ and the anisotropic electron-phonon coupling strength $\lambda_{\nk,\mkp}(\wj-\omega_{j'})$ are then defined by:
\begin{equation}
	\alpha^{2} F_{n\mathbf k,m\mathbf {k+q}}(\omega) 
	 = N_{\ef} \sum_{\nu} |g_{mn}^{\nu}(\mathbf{k},\mathbf{q})|^2 \delta(\omega-\omega_{\mathbf{q}\nu})~,
	\label{a2F_kko_1}
\end{equation}
where $N_{\ef}$ is the DOS per spin at the Fermi level. 

\begin{equation}
	\lambda_{\nk,\mkp}(\wj-\omega_{j'}) 
	= \int_{0}^{\infty} d\omega\  \alpha^{2} F_{n\mathbf k,m\mathbf {k+q}}(\omega) \frac{2\omega}{(\wj-\omega_{j'})^2+\omega^2}.
	\label{lambda_3}
\end{equation}

In the working equations below, the static Coulomb interaction is retained in the anomalous (pairing) channel, with its normal-state contribution treated as part of the reference electronic structure~\cite{margine2013,lucrezi2024}. Combining Eqs.~\ref{eq:Dyson}, \ref{eq:Sigma_decomp}, and \ref{eq:Sigma} yields three coupled equations for $Z_{n\mathbf{k}}$, $\chi_{n\mathbf{k}}$, and $\phi_{n\mathbf{k}}$:

\begin{equation}
    Z_{\nk}(i\wj) =  1 + \frac{k_{\mathrm B}T}{\wj N_{\ef}} \sum_{mj'}\int \frac{d \mathbf{q}}{\Omega_{\mathrm BZ}} \frac{\wjp Z_{m\mathbf{k}+\mathbf{q}}(i\wjp)}{\theta_{m\mathbf{k}+\mathbf{q}}(i\wjp)} \cdot\lambda_{\nk, m\mathbf{k}+\mathbf{q}} (\wj-\wjp)
\end{equation}

\begin{equation}
    \chi_{\nk}(i\wj) = - \frac{k_{\mathrm B}T}{N_{\ef}} \sum_{mj'}\int \frac{d \mathbf{q}}{\Omega_{\mathrm BZ}} \frac{\varepsilon_{m\mathbf{k}+\mathbf{q}}-\mu + \chi_{m\mathbf{k}+\mathbf{q}}(i\wjp)}{\theta_{m\mathbf{k}+\mathbf{q}}(i\wjp)}  \cdot \lambda_{\nk, m\mathbf{k}+\mathbf{q}} (\wj-\wjp)
\end{equation}

\begin{equation}
    \phi_{\nk}(i\wj) =  \frac{k_{\mathrm B}T}{N_{\ef}} \sum_{mj'}\int \frac{d \mathbf{q}}{\Omega_{\mathrm BZ}} \frac{\phi_{m\mathbf{k}+\mathbf{q}}(i\wjp)}{\theta_{m\mathbf{k}+\mathbf{q}}(i\wjp)}  \cdot \left[\lambda_{\nk, m\mathbf{k}+\mathbf{q}} (\wj-\wjp) - N_{\ef} W_{n\mathbf{k},m\mathbf{k}+\mathbf{q}}\right],
\end{equation}

where $\theta_{\nk}(i\wj) = [ \wj Z_{\nk}(i\wj) ]^2 + [ \varepsilon_{\nk} - \mu + \chi_{\nk}(i\wj)]^2 + [ \phi_{\nk}(i\wj)]^2$. Here $\mu$ is the chemical potential in the Eliashberg equations, whereas $\ef$ is the reference DFT Fermi energy. The frequency-independent $W_{n\mathbf{k},m\mathbf{k}+\mathbf{q}}$ follows from the static-screening approximation stated above.
These equations can be solved self-consistently at various temperatures, as implemented in \textsc{EPW}~\cite{lee2023,lucrezi2024}, for example.

In the isotropic limit, $Z$, $\chi$, and $\phi$ are taken to be independent of band index and wave vector on the Fermi surface, and the anisotropic spectral function is averaged over the Fermi surface for both electronic states,
\begin{equation}
\alpha^2F(\omega)=\frac{1}{N_{\ef}^2}\sum_{mn}\int\frac{d\mathbf{k}}{\Omega_{\mathrm BZ}}\int\frac{d\mathbf{q}}{\Omega_{\mathrm BZ}}\,\alpha^2F_{n\mathbf{k},m\mathbf{k+q}}(\omega)\,\delta(\varepsilon_{n\mathbf{k}}-\ef)\,\delta(\varepsilon_{m\mathbf{k}+\mathbf{q}}-\ef),
\label{eq:a2F_iso_SM}
\end{equation}
which with Eq.~\ref{a2F_kko_1} gives main-text Eq.~1. The energy of the intermediate state $m\mathbf{k}+\mathbf{q}$ is not fixed by the coupling: it is integrated over in the Eliashberg equations through $\theta_{m\mathbf{k}+\mathbf{q}}(i\omega_{j'})$, with a constant DOS or, in the full-bandwidth form, with the energy-dependent DOS~\cite{lucrezi2024,kogler2025}. The coupling therefore contains no energy-conserving delta function between the two electronic states; the phonon energy enters only through the propagator, i.e., through the Matsubara-frequency dependence of $\lambda(\omega_j-\omega_{j'})$.

\subsection{Electron--phonon coupling matrix elements in a local orbital basis}
\label{sec:epc_local}

In FHI-aims, electronic eigenstates are expanded in local crystal-periodic orbitals $\phi_{i\mathbf{k}}$,
\begin{equation}
    \psi_{m\mathbf{k}}(\mathbf{r}) = \sum_i C^i_{m\mathbf{k}} \, \phi_{i\mathbf{k}}(\mathbf{r}).
\end{equation}
The Cartesian matrix elements $\tilde{g}^{a\kappa}_{mn}$ entering main-text Eq.~7 are then
\begin{equation}\label{eq:epc_matrix}
    \tilde{g}^{a\kappa}_{mn}(\mathbf{k},\mathbf{q}) =
     \sum_{ij} \left(C^{i}_{m\mathbf{k}+\mathbf{q}}\right)^*
      \big[H^{a\kappa,(1)}_{ij}(\mathbf{k},\mathbf{q})
          - \varepsilon_{m\mathbf{k}+\mathbf{q}} S^{a\kappa,L}_{ij}(\mathbf{k},\mathbf{q})
          - \varepsilon_{n\mathbf{k}} S^{a\kappa,R}_{ij}(\mathbf{k},\mathbf{q}) \big] C^{j}_{n\mathbf{k}},
\end{equation}
where $H^{a\kappa,(1)}_{ij}$ is the first-order derivative of the Hamiltonian with respect to the displacement $R_{a\kappa}$ of atom $a$ along direction $\kappa$, and the one-sided overlap derivatives $S^{a\kappa,R}_{ij}=\langle\phi_i|\partial\phi_j/\partial R_{a\kappa}\rangle$ and $S^{a\kappa,L}_{ij}=\langle\partial\phi_i/\partial R_{a\kappa}|\phi_j\rangle=(S^{a\kappa,R}_{ji})^*$ add up to the overlap derivative $S^{a\kappa,(1)}_{ij}$. For metallic systems at $\mathbf{q}=0$, the Fermi level itself shifts under the perturbation, which adds a correction to the intraband elements:
\begin{equation}\label{eq:epc_intraband}
    \tilde{g}^{a\kappa}_{mm}(\mathbf{k},0) =
     \sum_{ij} \left(C^{i}_{m\mathbf{k}}\right)^* \left( H^{a\kappa,(1)}_{ij}(\mathbf{k},0)
    - \varepsilon_{m\mathbf{k}} S^{a\kappa,(1)}_{ij}(\mathbf{k},0) \right) C^{j}_{m\mathbf{k}}
    - \frac{\partial\ef}{\partial R_{a\kappa}},
\end{equation}
where $\partial\ef/\partial R_{a\kappa}$ is obtained by central differences of the chemical potential of the displaced self-consistent calculations. The Head--Gordon--Tully (HGT) approximation of main-text Eq.~10 replaces $\varepsilon_{m\mathbf{k}+\mathbf{q}}$ and $\varepsilon_{n\mathbf{k}}$ in Eq.~\ref{eq:epc_matrix} by $\ef$ for the interband elements; the intraband elements are always evaluated with Eq.~\ref{eq:epc_intraband}.

\subsection{Density of states at the Fermi level}

The electronic density of states (DOS) at the Fermi level, $N_{\ef}$, is a key quantity for electron--phonon coupling and superconductivity calculations.  
It is defined as
\begin{equation}
    N_{\ef} = \frac{1}{\Omega_{\mathrm BZ}} \sum_{n} \int_{\rm BZ} d\mathbf{k} \, \delta(\varepsilon_{n\mathbf{k}} - \ef),
\end{equation}
where $\Omega_{\mathrm BZ}$ is the Brillouin zone volume, $n$ labels electronic bands, and $\varepsilon_{n\mathbf{k}}$ are the Kohn--Sham energies.

In practice, the delta function is replaced by a normalized Gaussian, to allow numerical integration over a discrete $\mathbf{k}$-point grid:
\begin{equation}
    N_{\ef} \approx \sum_{n\mathbf{k}} w_{\mathbf{k}} \, \frac{1}{\sqrt{2\pi}\sigma_{\mathrm{el}}} \exp\Big[-\frac{(\varepsilon_{n\mathbf{k}} - \ef)^2}{2\sigma_{\mathrm{el}}^2}\Big],
\end{equation}
where $w_{\mathbf{k}}$ are normalized $\mathbf{k}$-point weights, $\sum_{\mathbf{k}}w_{\mathbf{k}}=1$, and $\sigma_{\mathrm{el}}$ is the electronic Gaussian standard deviation.

For metals, a dense $\mathbf{k}$-point sampling is essential to converge $N_{\ef}$ accurately, as it directly affects the electron-phonon coupling constant $\lambda$ and superconducting transition temperature $T_\text{c}$.

\subsection{Phonon wave vectors from supercells}
The direct FHI-aims superconductivity calculation is performed at the
$\Gamma$ point of a supercell.  A primitive-cell phonon with wave vector
$\mathbf{q}$ is folded to the supercell $\Gamma$ point when
\begin{align}
\mathbf{q}
=
\frac{i}{N_1}\mathbf{b}_1
+
\frac{j}{N_2}\mathbf{b}_2
+
\frac{k}{N_3}\mathbf{b}_3 ,
\qquad
i=0,\ldots,N_1-1 ,
\end{align}
and similarly for $j$ and $k$.  Thus an
$N_1 \times N_2 \times N_3$ supercell provides the electron--phonon
linewidths on the commensurate folded grid containing
\begin{align}
N_q^{\mathrm{folded}} = N_1 N_2 N_3
\end{align}
primitive-cell wave vectors. The $\mathbf{q}$ integral in the isotropic Eliashberg spectral function of the main text is thereby replaced by the sum over the $\Gamma$-point modes of the supercell, with $N_{\ef}$ taken per supercell.

%%%%%
%%%%%%%%%%
\section{Niobium: sampling and linewidth approximations}
\label{sec:si_nb}

Here we analyse the sensitivity of the Nb benchmark to electronic sampling, electronic broadening, SCF occupation width, SD electronic temperature, and the HGT approximation. Unless stated otherwise, the computational settings are those of the main-text Nb benchmark. Single-delta linewidths are evaluated at electronic temperatures of 0--25~K in steps of 5~K (0~K unless stated otherwise; 20~K for the HGT comparison). They include electronic transitions of both signs up to 1.8~eV, and the Gaussian that replaces the energy-conserving delta function is normalized over the full energy axis.

\subsection{Electronic sampling and the delta approximation}

\begin{figure}[H]
    \centering
    \includegraphics[width=\linewidth]{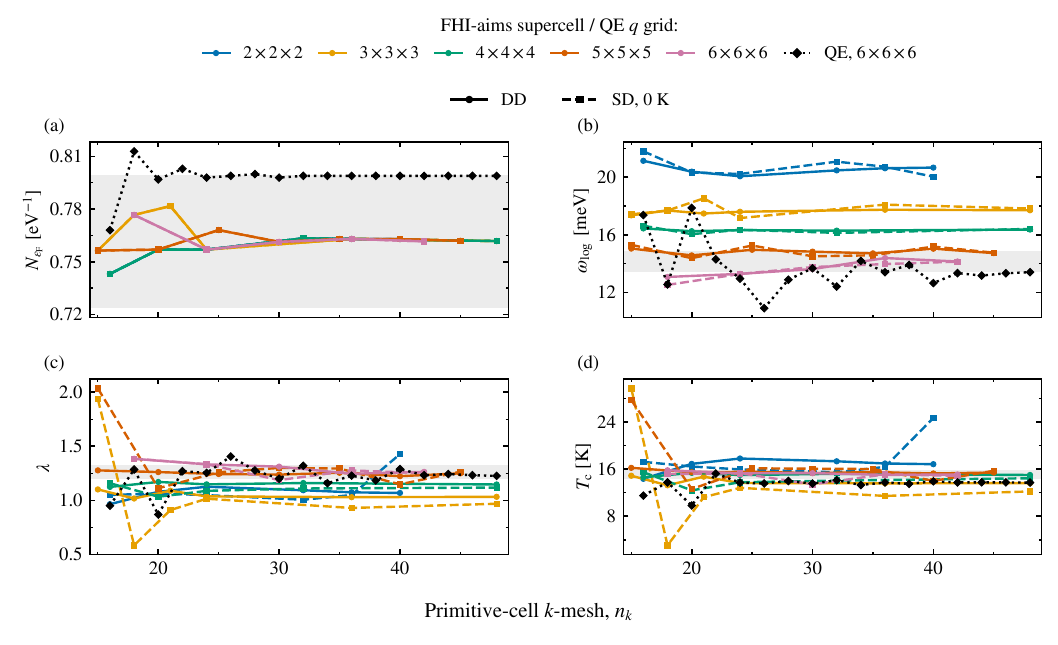}
    \caption{Nb electronic-sampling dependence for $2\times2\times2$ through $6\times6\times6$ supercells at $\sigma_{\mathrm{el}}=0.20$~eV. Solid lines and circles show DD; dashed lines and squares show SD at 0~K. Panels show (a) the electronic DOS per atom and per spin, (b) $\omega_{\log}$, (c) $\lambda$, and (d) Allen--Dynes $T_{\mathrm{c}}$. Colors identify supercell size and $n_k$ is the primitive-equivalent electronic mesh dimension. Gray bands are $\pm5\%$ about the $6\times6\times6$, $n_k=42$ DD values, separately for each observable; they are visual reference bands, not error bars. Black diamonds and dotted lines reproduce the QE $6\times6\times6$ $q$-grid reference from Fig.~1 of the main text, extending through $n_k=48$, at an electronic Gaussian standard deviation $\sigma_{\mathrm{el}}\approx0.212$~eV; both codes use $\mu^*=0.13$ and include $f_1f_2$.}
    \label{fig:si_nb_kmesh}
\end{figure}

Figure~\ref{fig:si_nb_kmesh} compares the double-delta (DD) Fermi-surface expression with the finite-energy single-delta (SD) expression at zero electronic temperature. For the $6\times6\times6$ cell at $n_k=42$ and $\sigma_{\mathrm{el}}=0.20$~eV, DD gives $\lambda=1.264$ and $T_{\mathrm{c}}=15.09$~K, whereas SD gives $\lambda=1.252$ and $T_{\mathrm{c}}=14.88$~K. The SD estimates exhibit isolated spikes, particularly for the $2\times2\times2$ cell, while the dense-mesh DD curves are smoother. Figure~\ref{fig:si_nb_temperature} examines the electronic-temperature sensitivity of these spikes.

\clearpage

\subsection{Electronic broadening}

\begin{figure}[H]
    \centering
    \includegraphics[width=\linewidth]{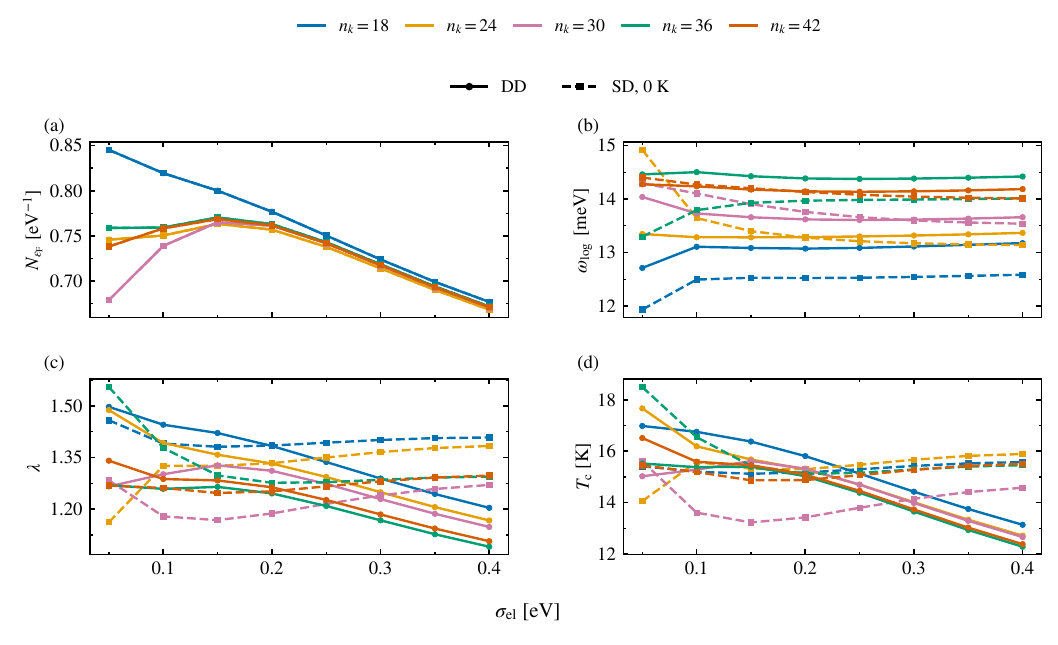}
    \caption{Electronic Gaussian broadening dependence for the $6\times6\times6$ Nb cell at primitive-equivalent electronic mesh dimensions $n_k=18$, 24, 30, 36, and 42. Panels show (a) the electronic DOS per atom and per spin, (b) $\omega_{\log}$, (c) $\lambda$, and (d) Allen--Dynes $T_{\mathrm{c}}$. DD results are solid lines with circles and SD results at 0~K are dashed lines with squares. The Gaussian SCF occupation width is fixed at 0.10~eV.}
    \label{fig:si_nb_broadening}
\end{figure}

Figure~\ref{fig:si_nb_broadening} isolates the electronic broadening dependence for the $6\times6\times6$ cell. This width is distinct from both the SCF occupation width and the 1~meV smoothing used to display the phonon spectra. DD $\lambda$ and $T_{\mathrm{c}}$ decrease substantially across the broadening range even for the densest electronic mesh, while $\omega_{\log}$ varies less. In this regime, SD $\lambda$ and $T_{\mathrm{c}}$ show much weaker broadening dependence and a broad, approximately flat plateau towards the higher broadenings, in contrast to the continuing decrease of DD.

For $n_k=42$, changing $\sigma_{\mathrm{el}}$ from 0.10 to 0.20~eV changes the DD DOS from 0.7583 to 0.7616~states/eV/spin/atom, $\lambda$ from 1.288 to 1.264, and $T_{\mathrm{c}}$ from 15.59 to 15.09~K. At 0.05~eV, the two densest electronic meshes differ by approximately 6.4\% in DD $T_{\mathrm{c}}$. These observations distinguish the comparatively small mesh dependence at 0.20~eV from a joint convergence in mesh and broadening.

\clearpage

\begin{figure}[H]
    \centering
    \includegraphics[width=\linewidth]{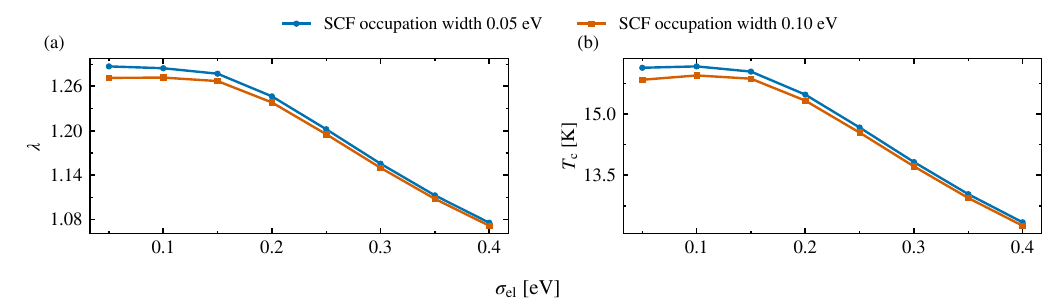}
    \caption{Sensitivity to the Gaussian SCF occupation width for a $5\times5\times5$ primitive-cell Nb supercell (125 atoms) with a $6\times6\times6$ supercell electronic mesh. Panels show DD (a) $\lambda$ and (b) Allen--Dynes $T_{\mathrm{c}}$ ($\mu^*=0.13$) versus electronic Gaussian standard deviation $\sigma_{\mathrm{el}}$. Blue circles and orange squares correspond to Gaussian SCF occupation widths of 0.05 and 0.10~eV, respectively. Both calculations use $\tilde{g}^{\mathrm{HGT}}$. The SCF occupation width controls the displaced self-consistent calculations; $\sigma_{\mathrm{el}}$ controls the subsequent Fermi-surface integration.}
    \label{fig:si_nb_occupations}
\end{figure}

Figure~\ref{fig:si_nb_occupations} compares sensitivity to the Gaussian SCF occupation width, which controls the displaced self-consistent calculations and is distinct from the electronic broadening. For the $5\times5\times5$ cell with a $6\times6\times6$ electronic grid at $\sigma_{\mathrm{el}}=0.20$~eV, DD gives $\lambda=1.2464$ and $T_{\mathrm{c}}=15.477$~K for a 0.05~eV SCF occupation width, compared with 1.2382 and 15.330~K for 0.10~eV: differences of less than 1\% at this sampling.

%\clearpage

\subsection{Spectra and discrete-mode moments}

\begin{figure}[H]
    \centering
    \includegraphics[width=3.4in]{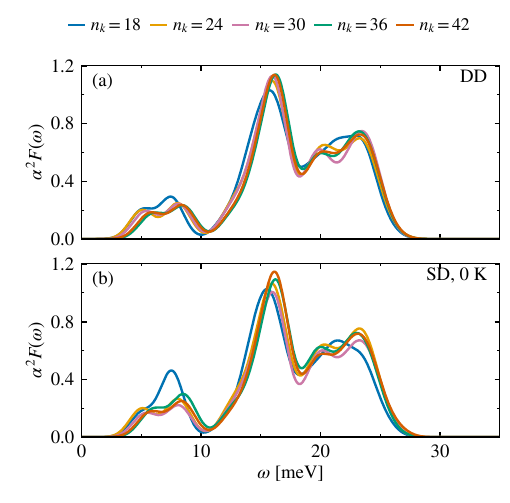}
    \caption{Nb spectral comparison for the $6\times6\times6$ cell at $\sigma_{\mathrm{el}}=0.20$~eV and an SCF occupation width of 0.10~eV. (a) DD and (b) SD at 0~K, for primitive-equivalent electronic mesh dimensions $n_k=18$, 24, 30, 36, and 42. The displayed spectra use a Gaussian width of 1~meV and the mode-frequency prefactor.}
    \label{fig:si_nb_spectra}
\end{figure}

Figure~\ref{fig:si_nb_spectra} shows the two spectral estimates for the largest cell at fixed electronic broadening. The spectra use 1~meV Gaussian broadening. The direct-mode moments used for $T_{\mathrm{c}}$ are independent of this plotting width. At $n_k=42$ and $\sigma_{\mathrm{el}}=0.20$~eV, integration of the broadened DD spectrum yields $\lambda=1.2747$, compared with the direct-mode value 1.2636, a difference of approximately 0.88\%.

\clearpage

\subsection{SD electronic temperature}

For the $6\times6\times6$, $n_k=42$ run at $\sigma_{\mathrm{el}}=0.20$~eV, changing the electronic temperature in the SD occupation factors from 0 to 25~K changes $\lambda$ from 1.2517 to 1.2790 and the Allen--Dynes estimate from 14.877 to 15.287~K. 

\begin{figure}[H]
    \centering
    \includegraphics[width=\linewidth]{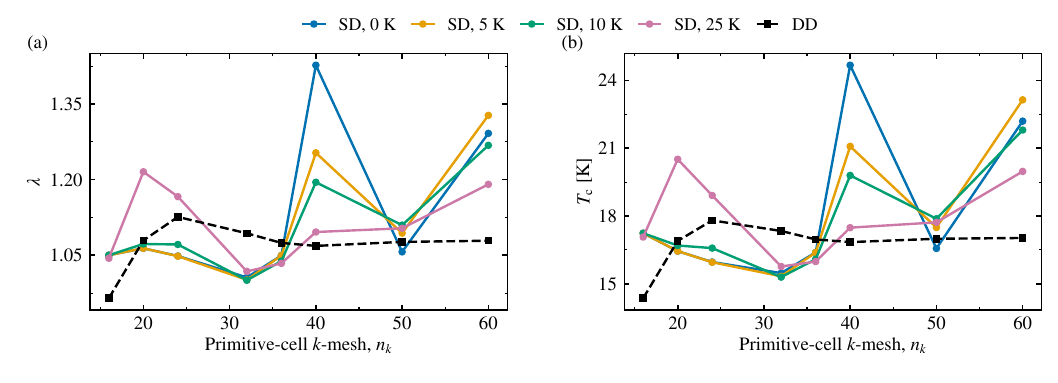}
    \caption{Electronic-temperature dependence of SD (a) $\lambda$ and (b) Allen--Dynes $T_{\mathrm{c}}$ for the $2\times2\times2$ Nb supercell (8 atoms), versus primitive-equivalent electronic mesh dimension $n_k$. Colored solid lines and circles show SD at 0, 5, 10, and 25~K; black dashed lines and squares show the temperature-independent DD reference. The Gaussian SCF occupation width is fixed at 0.10~eV, the electronic Gaussian standard deviation is $\sigma_{\mathrm{el}}=0.20$~eV, and $\mu^*=0.13$. Transition temperatures include $f_1f_2$.}
    \label{fig:si_nb_temperature}
\end{figure}

Regarding the numerical stability of the SD expression, Figure~\ref{fig:si_nb_temperature} shows the corresponding mesh dependence for the $2\times2\times2$ cell. Raising the SD electronic temperature from 0 to 25~K reduces the $n_k=40$ peak in $\lambda$ from 1.427 to 1.096 and in $T_{\mathrm{c}}$ from 24.68 to 17.48~K; DD gives 16.84~K at this mesh. The $n_k=60$ upturn persists, with SD $T_{\mathrm{c}}$ decreasing from 22.20 to 19.98~K, compared with DD at 17.03~K. Thus in this temperature range and for this small cell,  finite electronic temperature suppresses some spikes but does not completely remove the sensitivity, for which we expect higher electronic temperatures are required. 

\clearpage

\subsection{Comparison of $\tilde{g}^{\mathrm{HGT}}$ and $\tilde{g}$}
\label{sec:si_nb_hgt}

\begin{figure}[H]
    \centering
    \includegraphics[width=\linewidth]{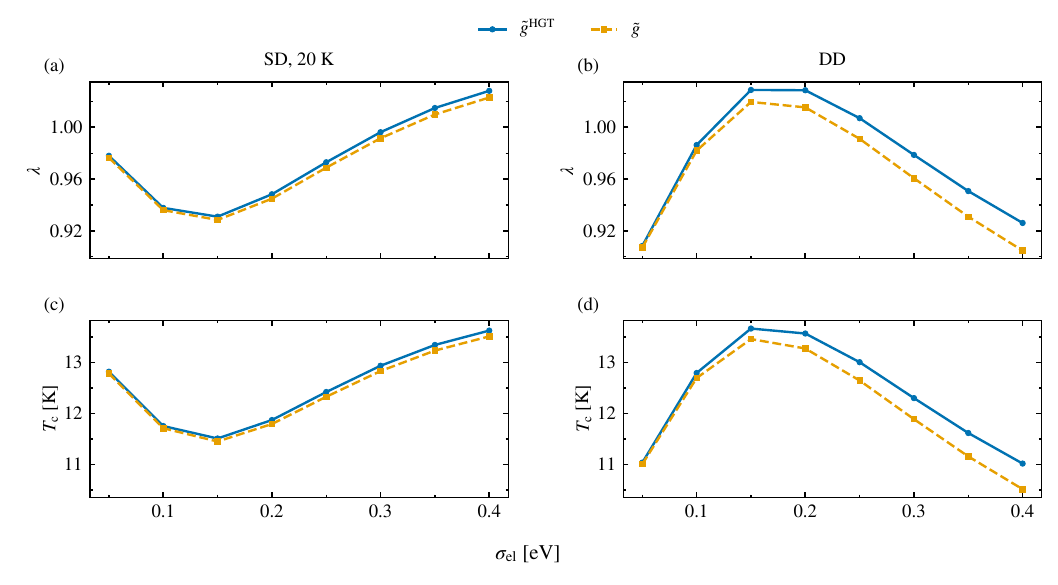}
    \caption{Comparison for the 27-atom Nb cell using $\tilde{g}^{\mathrm{HGT}}$ [main-text Eq.~10, blue circles] and $\tilde{g}$ [Eq.~\ref{eq:epc_matrix}, orange squares] versus electronic Gaussian broadening $\sigma_{\mathrm{el}}$. Panels (a,b) show $\lambda$ and (c,d) Allen--Dynes $T_{\mathrm{c}}$ for SD at 20~K (left) and DD (right). The supercell $k$ mesh is $12\times12\times12$, Gaussian occupations have width 0.10~eV, and $\mu^*=0.13$.}
    \label{fig:si_nb_hgt}
\end{figure}

Figure~\ref{fig:si_nb_hgt} compares results obtained with $\tilde{g}^{a\kappa,\mathrm{HGT}}_{mn}$ [main-text Eq.~10]~\cite{maurer_ab_2016} and $\tilde{g}^{a\kappa}_{mn}$ [Eq.~\ref{eq:epc_matrix}] for a $3\times3\times3$ primitive-cell Nb supercell (27 atoms) and a $12\times12\times12$ supercell $k$ mesh, equivalent to $36\times36\times36$ primitive-cell sampling. Both calculations use PBE, scalar atomic ZORA, the 2020 \texttt{lightdense} settings, 0.10~eV Gaussian occupations, and $\mu^*=0.13$. The SD electronic temperature is 20~K and the electronic Gaussian standard deviation spans 0.05--0.40~eV. The inputs use symmetry-reduced unshifted $k$ meshes, symmetry-reduced finite displacements of 0.001~\AA, an acoustic sum rule, a 1.8~eV cutoff on electronic transition energies in the SD sum, and all eigenstates of the chosen basis. The spectral width is 1~meV and the phonon cutoff is 2~meV. The quoted $\lambda$ and Allen--Dynes $T_{\mathrm{c}}$ (including $f_1f_2$) are evaluated from discrete modes.

Across this broadening range, the results obtained with $\tilde{g}^{\mathrm{HGT}}$ and $\tilde{g}$ (indices suppressed) agree within 0.51\% in $\lambda$ and 0.84\% in $T_{\mathrm{c}}$ for SD, and within 2.31\% and 4.57\%, respectively, for DD. Relative differences use the results obtained with $\tilde{g}^{\mathrm{HGT}}$ as reference. Their phonon Hessians, phonon DOS, and electronic DOS are identical. This comparison tests the sensitivity to the HGT approximation for this Nb setup.

\clearpage

\bibliography{references}
\bibliographystyle{apsrev4-2}